\documentclass[aps,prd,twocolumn,nofootinbib,floatfix]{revtex4-2}

\usepackage{amsmath,amssymb,bm}
\usepackage{graphicx}
\usepackage{braket}
\usepackage{booktabs}
\usepackage{dcolumn}
\usepackage[dvipsnames]{xcolor}
\usepackage{tikz}
\usetikzlibrary{quantikz}
\usepackage[colorlinks=true,linkcolor=RoyalBlue,citecolor=RoyalBlue,urlcolor=RoyalBlue]{hyperref}
\usepackage{orcidlink}

\definecolor{kickc}{HTML}{257DE0}
\definecolor{filtc}{HTML}{00B894}
\definecolor{measc}{HTML}{F47230}
\tikzset{
  kickgate/.style={fill=kickc!13, draw=kickc!70!black, thick},
  filtgate/.style={fill=filtc!15, draw=filtc!55!black, thick},
  rotgate/.style={fill=black!5, draw=black!65},
  measgate/.style={fill=measc!12, draw=measc!75!black},
}

\newcolumntype{d}{D{.}{.}{-1}}
\newcommand{\Om}{\ket{\Omega}}
\newcommand{\rsp}{\rho_{\rm sp}}
\newcommand{\rtr}{\rho_{\rm tr}}
\newcommand{\rkick}{\rho_{\rm kick}}
\newcommand{\Seff}{S_{\rm eff}}
\newcommand{\Zeff}{Z_{\rm eff}}
\newcommand{\Ocal}{\mathcal{O}}

\newcommand{\order}{\mathcal{O}}

\newtheorem{proposition}{Proposition}

\begin{document}

\title{Improving the success probability of Haag--Ruelle wave-packet preparation on quantum computers}

\author{Saurabh Rai\,\orcidlink{0009-0004-1080-2370}\,}
\email{saurabhrai25@iitk.ac.in}
\affiliation{Indian Institute of Technology Kanpur, Kanpur 208016, Uttar Pradesh, India}

\date{\today}

\begin{abstract}
Preparing wave packets of composite particles on an interacting vacuum is the first step of a real-time quantum simulation of hadron scattering. Haag--Ruelle creation operators for lattice gauge theories, QCD included, have been formulated for quantum computation as a linear combination of unitaries (LCU) [Phys.\ Rev.\ D \textbf{112}, 034506 (2025)], whose success probability is suppressed by the squared one-norms of the spatial smearing and of the unitary decomposition of the interpolator and decreases with the packet volume in the regime studied here. Because the vacuum is an energy eigenstate, a separable Haag--Ruelle source acting on it is a spectral filter applied to a smeared local excitation; in a finite box we take such filtered sources as targets. We create the excitation with a unitary kick, select its odd part with one ancilla, and apply the filter with generalized quantum signal processing. Since the filter removes much of the distortion caused by a finite kick, the kick angle need not be small. For static sources we prove a lower bound on the success probability at fixed fidelity in terms of the spectral weight of the excitation inside the energy window and the sixth moment of the source, and we estimate the optimum with a Poisson model. In sparse-matrix simulations of the lattice Schwinger model, the success probability for stationary packets stays approximately constant as they widen, at fidelities above $0.997$, whereas that of the LCU decreases steadily. For two counter-propagating packets on $20$ sites, a sequential kick-and-filter preparation reaches the fidelity of a termwise spatial LCU with the same filters with more than ten times its success probability. The phase convention of the smearing functions leaves the target unchanged but strongly affects the finite kicks. A gate-level circuit reproduces the single-packet result, and we discuss when the gains would carry over to mesonic sources in QCD.
\end{abstract}

\maketitle

\section{Introduction}
\label{sec:intro}

Scattering experiments are the main window onto the strong interaction, yet a first-principles description of a hadronic collision \emph{in real time} remains out of reach of classical computation. Euclidean lattice QCD extracts masses, matrix elements and, through finite-volume relations, elastic and some inelastic scattering amplitudes~\cite{Luscher1986,Briceno2018}, but it cannot follow a collision step by step. The Hamiltonian formulation of lattice gauge theory~\cite{KogutSusskind1975} provides a starting point for real-time quantum simulation. For suitably digitized models, efficient algorithms can evolve the state, and repeated measurements can estimate selected collision observables~\cite{JLP2012,JLP2014,Bauer2023,DiMeglio2024,Banuls2020,Klco2022}. Steady progress in error correction~\cite{Bluvstein2024,Google2025} makes it timely to ask which parts of such a simulation are expensive, and how they can be made cheaper.

Preparing the initial state is a surprisingly hard part of such a simulation. One needs two well-separated wave packets of stable particles, with chosen momenta, on top of the interacting vacuum $\Om$. Adiabatic state preparation~\cite{JLP2012,JLP2014,JLP2014ferm,Barata2021} usually starts from free-theory wave packets of elementary particles; continuing such packets into confined hadrons is problematic, although other adiabatic paths, starting for instance in a confining strong-coupling regime, remain possible~\cite{Turco2025}. In the Schwinger model, scalable circuits have prepared the vacuum on $100$ qubits~\cite{Farrell2024vac} and simulated hadronic wave packets on $112$ qubits~\cite{Farrell2024had}. Related work includes a scalar-field simulation on $120$ qubits~\cite{Zemlevskiy2024} and proposals and simulations for other low-dimensional models~\cite{Farrell2025W,Davoudi2024,Davoudi2025,Chai2023,Chai2025,Schuhmacher2025}. Studies of meson scattering also use tensor networks and propose protocols for analog simulators~\cite{Rigobello2021,Surace2021,Belyansky2024,Bennewitz2024}. Many of these approaches exploit structure (translation invariance, small local Hilbert spaces, classical pre-optimization) that is not obviously available in three-dimensional QCD.

A general alternative was put forward in Refs.~\cite{Turco2024,Turco2025}. The construction rests on Haag--Ruelle scattering theory~\cite{Haag1958,Ruelle1962,Duncan2012}, which builds creation operators for stable particles, elementary or composite, with an isolated mass shell. One starts from a local operator $\Ocal(x)$ with a nonzero overlap with the particle and smears the Heisenberg-picture operator $\Ocal(t,x)$ with a suitable test function. Haag--Ruelle theory has also been formulated for gapped quantum spin systems under additional spectral and locality assumptions~\cite{Bachmann2016}, and Ref.~\cite{Turco2025} worked out the construction for $U(1)$, $SU(2)$ and $SU(3)$ gauge theories in one and three spatial dimensions, including interpolators for pions and nucleons. On a quantum computer the smeared operator is implemented as a linear combination of unitaries (LCU)~\cite{ChildsWiebe2012,Childs2017}, which succeeds only with probability~\cite{Turco2025}
\begin{equation}
  \rho \;\sim\; \frac{Z\,\delta p^{\,d}}{C^2\, \bar E}
  \label{eq:turco_rho}
\end{equation}
for a scalar interpolator. Here $\delta p$ is the linear size of the momentum support, $d$ the number of spatial dimensions, $\bar E$ the energy, $Z$ the squared field-normalization factor in the scalar matrix element, and $C$ the one-norm of the decomposition of $\Ocal$ into unitaries. Narrow momentum distributions therefore make the preparation expensive, as do the long unitary expansions of staggered-fermion QCD interpolators. Reference~\cite{Turco2025} estimates inverse success probabilities of order $10^4$ for pions and $10^8$ for nucleons and identifies the success probability as the main issue to be addressed. Amplitude amplification~\cite{Brassard2002} reduces this cost only quadratically.

In this paper we show how to remove the explicit dependence of the success probability on the packet volume and on $C$, under conditions on the source that we state precisely. The starting point is elementary. Because the vacuum is an eigenstate of the Hamiltonian, the time smearing of a separable Haag--Ruelle operator acts on the vacuum as a function of the Hamiltonian, so that
\begin{equation}
  a^\dagger_\psi \Om \;\propto\; F(H-E_0)\,G\,\Om, \qquad G=\sum_x g(x)\,\Ocal(x),
  \label{eq:key}
\end{equation}
a spectral filter $F$ applied to a smeared local excitation $G\Om$. The two factors can then be implemented separately. We create the excitation with a unitary \emph{kick} $e^{i\theta G}$ and select its odd part $\sin(\theta G)\Om$ with one ancilla, a construction used earlier in linear-response algorithms~\cite{Roggero2019,Roggero2020}. There the angle was kept small, so that the unfiltered odd branch was approximately proportional to $G\Om$, and the success probability was correspondingly small~\cite{Roggero2020}. Here the excitation is followed by a coherent energy filter, implemented with generalized quantum signal processing (GQSP)~\cite{Motlagh2024}, which removes much of the distortion produced by a finite kick in our examples. The angle can then be chosen to maximize the success probability. For moving packets we introduce a \emph{time-split} kick whose first-order term reproduces the moving source near the selected energy, with a multiplier bounded by one that does not amplify high-energy components; its higher orders are tested numerically.

For a static source the resulting success probability at fixed fidelity is bounded from below by a quantity that involves only the spectral weight $\eta$ of the excitation inside the window and the sixth moment of the normalized source (Proposition~\ref{prop:bound}). Uniform bounds on $\eta$ and $\mu_6$ make this guarantee independent of the packet volume, and we give a sufficient condition on connected vacuum correlations for the second (Proposition~\ref{prop:cumulant}); the first is an independent hypothesis about the source and the window. A Poisson model, exact for a linear free-boson source when the filter rejects the higher odd sectors, estimates the optimum as $\eta/e$ and the gain over the spatial LCU as
\begin{equation}
  \frac{\rkick}{\rsp} \;\simeq\; \frac{C^2\,\|g\|_1^2}{e\,\langle G^2\rangle} \;\simeq\; \frac{C^2\,\Seff}{e\,\chi_\Ocal}\,,
  \label{eq:gain_intro}
\end{equation}
where $\Seff$ is the effective number of cells in the packet and $\chi_\Ocal$ a static vacuum correlator of the interpolator.

We test these statements in sparse-matrix simulations of the lattice Schwinger model~\cite{Schwinger1962,Coleman1976,Banks1976}, a standard test bed for quantum simulation of gauge theories~\cite{Martinez2016,Muschik2017,Klco2018,Farrell2024vac}, on open chains of up to $24$ sites. Our main findings are:
\begin{itemize}
\item for stationary packets, success probabilities of $0.115$--$0.145$, approximately flat over the tested widths, with fidelity above $0.997$ with the filtered linear reference;
\item a rigorous lower bound that lies between approximately $0.035$ and $0.053$ at guaranteed fidelity $0.96$ for all tested widths at $N=16$, $20$, and $24$;
\item the gain formula, Eq.~\eqref{eq:gain_intro}, accurate to $3$--$13\%$ for the static scan at $N=20$ with packets wider than one cell;
\item moving packets whose energy centroids follow those of the (filtered) reference packets;
\item two counter-propagating packets on $20$ sites prepared at the fidelity of a spatial LCU with the same filters with $10$--$11$ times its success probability, and with $16$--$18$ times when only the success probability is maximized, together with a characterization of the finite-volume two-packet reference itself;
\item a strong dependence of the two-packet preparation on the common phase origin of the smearing functions, which leaves the target unchanged; with an origin selected separately for each configuration and protocol, both protocols exceed the fidelity of their matched LCUs by at least $10^{-3}$, with gains of $6.6$--$12.6$;
\item a gate-level PennyLane~\cite{PennyLane} implementation that reproduces the single-packet result.
\end{itemize}
We also discuss what these results imply, and do not imply, for three-dimensional QCD.

The paper is organized as follows. Section~\ref{sec:hr} defines the target states and the LCU benchmark. Section~\ref{sec:method} presents the kick-and-filter method, the lower bound and the Poisson model. Section~\ref{sec:model} describes the model and numerical setup, and Sec.~\ref{sec:results} the results. Section~\ref{sec:qcd} discusses QCD, and Sec.~\ref{sec:conclusions} concludes. Technical details are collected in the Appendixes.

\section{Filtered sources and the LCU benchmark}
\label{sec:hr}

\subsection{Creation operators as spectral filters}

Let $H$ be a lattice Hamiltonian with a unique, gapped vacuum, $H\Om=E_0\Om$, and let $\Ocal(x)$ be a local operator, the \emph{interpolator}, with $\braket{p|\Ocal(x)|\Omega}\neq 0$ for the one-particle states $\ket{p}$ of interest. A Haag--Ruelle-type creation operator has the form~\cite{Haag1958,Ruelle1962,Duncan2012,Turco2025}
\begin{equation}
  a^\dagger_\psi = \sum_x \int\! dt\;\psi(t,x)\, e^{iHt}\,\Ocal(x)\,e^{-iHt},
  \label{eq:hr}
\end{equation}
with a smooth test function $\psi(t,x)$ whose Fourier transform isolates a neighborhood of the desired part of the one-particle energy--momentum spectrum. Acting on the vacuum, the rightmost evolution gives a phase, and inserting a complete set of energy eigenstates $\ket{n}$ gives
\begin{equation}
  \braket{n|a^\dagger_\psi|\Omega} = \sum_x \tilde\psi\big(E_n-E_0,\,x\big)\,\braket{n|\Ocal(x)|\Omega},
  \label{eq:hr_vac}
\end{equation}
with $\tilde\psi(\omega,x)=\int dt\, e^{i\omega t}\psi(t,x)$. We choose a separable smearing, $\tilde\psi(\omega,x)=F(\omega)\,g(x)$. Here $g(x)$ is the spatial profile of the packet, including the phase $e^{ikx}$ that sets its momentum, and $F$ is a smooth energy window that equals one on the part of the one-particle band occupied by the packet and is small on the vacuum, on other species, and on multiparticle states. Then $a_\psi^\dagger\Om=F(H-E_0)G\Om$, and we define the target state
\begin{equation}
  \ket{\Psi_{\rm ref}} \;=\; \frac{F(H-E_0)\,G\Om}{\|F(H-E_0)\,G\Om\|}, \qquad G=\sum_x g(x)\Ocal(x).
  \label{eq:target}
\end{equation}
A general spacetime smearing would give an $x$-dependent filter, and the infinite-volume construction propagates an on-shell packet with the one-particle dispersion~\cite{Turco2025,Bachmann2016}. The separable choice is what we implement and compare, so we use Eq.~\eqref{eq:target} as an \emph{operational} definition: a finite-volume, Haag--Ruelle-inspired filtered source. Its one-particle amplitudes are, up to conventions, $F(E_p-E_0)\,\hat g(p)\,\braket{p|\Ocal(0)|\Omega}$ in a translation-invariant system, so its momentum profile is that of $g$ multiplied by the energy dependence of the window and of the overlap. On our open chains $k$ is a label of the source rather than a conserved momentum. Two remarks delimit what the window does. First, an energy window alone selects the one-particle band only if no other state of the same quantum numbers is degenerate with the occupied part of the band; a boosted particle can be degenerate with a multiparticle state of different total momentum, and then additional momentum or symmetry selectivity is needed. Second, the lattice scattering theory of Ref.~\cite{Bachmann2016} assumes translation covariance and a Lieb--Robinson bound, and its multiparticle statements are asymptotic. We do not invoke it for our open, Gauss-law-reduced chains; we characterize the spectral content of our reference states numerically instead (Sec.~\ref{sec:res_single}).

\subsection{Success probability of the LCU implementation}

Reference~\cite{Turco2025} implements Eq.~\eqref{eq:hr} as an LCU over lattice sites, time samples, and the unitaries $U_j$ of the interpolator, $\Ocal(x)=\sum_{j}c_jU_j(x)$ with $\sum_j|c_j|=C$. Postselection on the LCU register succeeds with probability~\cite{Turco2025}
\begin{equation}
  \rho = \frac{\|a^\dagger_\psi\Om\|^2}{\alpha^2},\qquad \alpha = C\sum_{x,t}\delta t\,|\psi(t,x)|.
  \label{eq:alpha}
\end{equation}
For a separable smearing $\alpha = C\,\|g\|_1\,\|f\|_1$, where $f$ is the time-domain filter. A natural benchmark, and the one we use throughout, is a spatial LCU followed by the same coherent filter as our method. It succeeds with probability
\begin{equation}
  \rsp \;=\; \frac{\|F G\Om\|^2}{C^2\|g\|_1^2} \;=\; \frac{\Zeff}{C^2\,\Seff},
  \label{eq:rho_lcu}
\end{equation}
where we have introduced the effective packet size and the effective overlap,
\begin{equation}
  \Seff = \frac{\|g\|_1^2}{\|g\|_2^2},\qquad \Zeff = \frac{\|FG\Om\|^2}{\|g\|_2^2}.
  \label{eq:seff}
\end{equation}
The time-sampled LCU of Ref.~\cite{Turco2025} with the same window succeeds with $\rsp/\|f\|_1^2$; Sec.~\ref{sec:filtercost} compares the two ways of realizing the filter. For a Gaussian profile of width $\sigma$ (in units of the source spacing), $\Seff\simeq(2\sqrt{\pi}\,\sigma)^d$, while $\Zeff$ tends to a constant once $\sigma$ exceeds the correlation length, provided the source has a nonzero response at the packet momentum and the window retains an appreciable part of it; a short correlation length alone guarantees neither. Equation~\eqref{eq:rho_lcu} thus contains the volume dependence of Eq.~\eqref{eq:turco_rho}: $\rsp$ falls as the inverse packet volume, that is, as $\delta p^{\,d}$. We evaluate Eq.~\eqref{eq:rho_lcu} with $C=1$, which is the one-norm of the Pauli decomposition of the bilinears used below. The probability $\rsp$ is invariant under a rescaling $\Ocal\to a_0\Ocal$, because $C$ and $\|FG\Om\|$ scale together, so no normalization convention can change it.

The origin of the penalty is clear from Eq.~\eqref{eq:rho_lcu}. An LCU pays for every term of $\sum_x g(x)\Ocal(x)$ separately, so the cost is set by $\|g\|_1^2$. The state it produces, however, has norm squared $\|g\|_2^2\Zeff$, because the contributions of distant cells add incoherently. The ratio of the two is the packet volume.

\section{Kick-and-filter preparation}
\label{sec:method}

\subsection{Unitary kick}

Instead of block-encoding $G$, we exponentiate it. For a Hermitian generator the kick
\begin{equation}
  K(\theta) = e^{i\theta G} = \prod_x e^{i\theta g(x)\Ocal(x)}
  \label{eq:kick}
\end{equation}
factorizes whenever the interpolators on different cells commute, as they do for the bilinears of Sec.~\ref{sec:model}, which act on disjoint unit cells. It is then a single layer of few-qubit rotations, whose depth does not depend on the packet size. Expanding in $\theta$,
\begin{equation}
  K(\theta)\Om = \Om + i\theta\,G\Om - \tfrac{\theta^2}{2}G^2\Om - \tfrac{i\theta^3}{6}G^3\Om + \cdots,
  \label{eq:kick_exp}
\end{equation}
the linear term is the unnormalized target $G\Om$. The filter $F(H-E_0)$ removes the vacuum, because $F(0)\simeq0$, and all components of the higher powers whose energy lies outside the window. What it cannot remove are the components of $G^2\Om$, $G^3\Om,\ldots$ inside the window. Writing $v=FG\Om$, $\beta=FG^2\Om$, and $u=FG^3\Om$ and neglecting the vacuum term,
\begin{align}
  \frac{F e^{i\theta G}\Om}{i\theta}&=v+\frac{i\theta}{2}\,\beta-\frac{\theta^2}{6}\,u+\order(\theta^3),\nonumber\\
  \frac{F \sin(\theta G)\Om}{\theta}&=v-\frac{\theta^2}{6}\,u+\order(\theta^4).
  \label{eq:orders}
\end{align}
The full kick therefore distorts the state at first order in $\theta$, with leading infidelity $\theta^2\|\beta_\perp\|^2/(4\|v\|^2)$, where $\beta_\perp$ is the component of $\beta$ orthogonal to $v$; the coefficient is $2.6\times10^{-3}$ for the static $\Ocal_3$ source at $N=16$ and $\sigma=2$. The odd kick of Sec.~\ref{sec:oddkick} removes the even term, and its distortion starts at order $\theta^2$, with an infidelity of order $\theta^4$ (Appendix~\ref{app:poisson}). Here and below $\langle G^2\rangle\equiv\braket{\Omega|G^2|\Omega}$.

\subsection{Odd kick with one ancilla}
\label{sec:oddkick}

With one ancilla $b$,
\begin{align}
  H_b\,e^{i\theta\,G\otimes Z_b}\,H_b\;\Om\ket{0}_b
  &= \cos(\theta G)\Om\ket{0}_b \nonumber\\
  &\quad+ i\sin(\theta G)\Om\ket{1}_b ,
  \label{eq:odd}
\end{align}
where $H_b$ is a Hadamard gate. Postselecting $b=1$ gives $\sin(\theta G)\Om$, which contains only odd powers of the source. The same one-ancilla construction, in a different ancilla basis, was used to prepare $\sin(\gamma\Ocal)\ket{\psi_0}$ in the linear-response algorithm of Ref.~\cite{Roggero2019}, and Ref.~\cite{Roggero2020} compared it with an LCU of $\Ocal$. In those works the angle was kept small, so that $\sin(\gamma\Ocal)\ket{\psi_0}\simeq\gamma\Ocal\ket{\psi_0}$, and the LCU gave a higher success probability at high fidelity in the examples of Ref.~\cite{Roggero2020}. The difference here is the subsequent energy filter. It removes the components of the higher powers that lie outside the window, and the remaining distortion turns out to be small even at the angle that maximizes the success probability (Sec.~\ref{sec:res_poisson}).

Removing the even powers matters for two packets. The term $\tfrac12\theta^2G_B^2\Om$ of the kick that creates packet $B$ has weight inside the total-energy window of the two-packet state; for the static $\Ocal_3$ source at $N=16$ and $\sigma=2$, $\|FG^2\Om\|^2/\|FG\Om\|^2=0.054$ even for the single-packet window. Our two-packet controls with full kicks confirm that these terms are harmful (Sec.~\ref{sec:res_two}). Cancelling even powers is, however, a statement about powers of the source, not about particle number. Without an additional symmetry or a source linear in free-particle ladder operators, odd powers can also populate other sectors, and $\braket{\Omega|G^3|\Omega}$ need not vanish. For the static $\Ocal_3$ source used below, $iG$ is a real antisymmetric matrix in a basis in which the vacuum is real, so the odd branch has no vacuum component at all; for the moving sources of Sec.~\ref{sec:split} it does, with squared amplitude of order $10^{-4}$ before filtering. In every case the filter removes the vacuum.

The odd kick is a two-term LCU with coefficients $\pm1/(2i)$, of total absolute weight one, so it does not reintroduce a one-norm penalty. Its circuit cost requires care. The uncontrolled kick factorizes over disjoint cells and has constant depth. In the controlled version $e^{i\theta G\otimes Z_b}=\prod_x e^{i\theta g(x)\Ocal(x)\otimes Z_b}$, every factor acts on the ancilla $b$, so a direct implementation applies the factors one after another, with depth proportional to the number $L$ of active cells. With extra qubits one can instead fan $b$ out into a cat state of one ancilla per cell, apply the $L$ controlled rotations in parallel in constant depth, and uncompute the fan-out. With gates of bounded fan-in, the fan-out tree and its inverse cost $\order(\log L)$ depth for suitable connectivity. Truncating the Gaussian tails of $g$ at a desired precision bounds $L$.

For a single cell and the interpolator $\Ocal_3$ defined below, $\Ocal_3^3=\Ocal_3$, so $\sin(\theta\Ocal_3)=\sin\theta\,\Ocal_3$, and at $\theta=\pi/2$ the odd kick coincides with the spatial LCU followed by the same filter. Our narrowest packets are approximately single-cell and reproduce this limit.

\subsection{Coherent spectral filter}
\label{sec:gqsp}

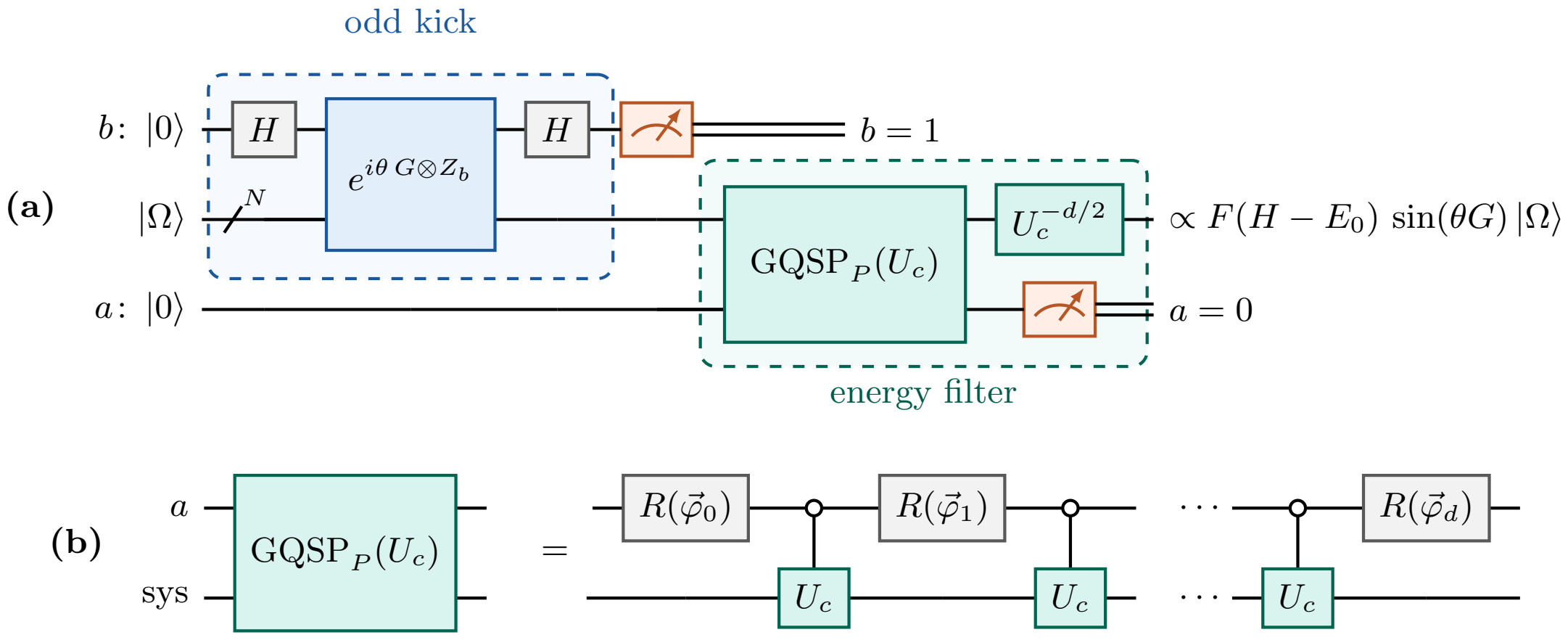
\begin{figure*}[t]
\centering
\textbf{(a)}\hspace{0.4em}
\begin{quantikz}[row sep={0.82cm,between origins}, column sep=0.28cm]
\lstick{$b\colon\ket{0}$} & \gate[style={rotgate}]{H}\gategroup[2,steps=3,style={dashed,rounded corners,draw=kickc!70!black,fill=kickc!4,inner xsep=3pt,inner ysep=3pt},background,label style={label position=above,anchor=south,yshift=0.05cm,text=kickc!70!black}]{\small odd kick} & \gate[2,style={kickgate}]{\,e^{i\theta\,G\otimes Z_b}\,} & \gate[style={rotgate}]{H} & \meter[measgate]{} & \cw \rstick{$b=1$} \\
\lstick{$\ket{\Omega}$} & \qwbundle{N} & \qw & \qw & \qw & \gate[2,style={filtgate}]{\;\mathrm{GQSP}_P(U_c)\;}\gategroup[2,steps=2,style={dashed,rounded corners,draw=filtc!55!black,fill=filtc!5,inner xsep=3pt,inner ysep=3pt},background,label style={label position=below,anchor=north,yshift=-0.18cm,text=filtc!50!black}]{\small energy filter} & \gate[style={filtgate}]{U_c^{-d/2}} & \qw \rstick{$\propto F(H-E_0)\,\sin(\theta G)\ket{\Omega}$} \\
\lstick{$a\colon\ket{0}$} & \qw & \qw & \qw & \qw & \qw & \meter[measgate]{} & \cw \rstick{$a=0$}
\end{quantikz}
\\[0.35cm]
\textbf{(b)}\hspace{0.4em}
\begin{quantikz}[row sep={0.82cm,between origins}, column sep=0.28cm]
\lstick{$a$} & \gate[2,style={filtgate}]{\mathrm{GQSP}_P(U_c)} & \qw & \midstick[2,brackets=none]{=} & \gate[style={rotgate}]{R(\vec\varphi_0)} & \octrl{1} & \gate[style={rotgate}]{R(\vec\varphi_1)} & \octrl{1} & \qw & \ \cdots\ & \octrl{1} & \gate[style={rotgate}]{R(\vec\varphi_d)} & \qw \\
\lstick{sys} & & \qw & & \qw & \gate[style={filtgate}]{U_c} & \qw & \gate[style={filtgate}]{U_c} & \qw & \ \cdots\ & \gate[style={filtgate}]{U_c} & \qw & \qw
\end{quantikz}
\caption{Kick-and-filter circuit. (a)~Starting from the vacuum $\Om$ of $N$ qubits, a Hadamard-sandwiched controlled kick on ancilla $b$ produces $\sin(\theta G)\Om$ upon measuring $b=1$, Eq.~\eqref{eq:odd}. The controlled kick is a product of commuting factors $e^{i\theta g(x)\Ocal(x)\otimes Z_b}$, one per cell, each acting on its cell and on $b$; for $\Ocal_3$ each factor is $e^{i\theta g(x)(Y_xX_{x+1}-X_xY_{x+1})Z_b/2}$, two commuting three-qubit Pauli rotations. Because all factors share $b$, they are applied sequentially unless $b$ is first fanned out (Sec.~\ref{sec:oddkick}). GQSP then applies the polynomial $P(U_c)$ of Eq.~\eqref{eq:poly} to $U_c=e^{-i\tau(H-c)}$ using ancilla $a$, and $U_c^{-d/2}$ removes the factor $z^{d/2}$. The energy filter succeeds when $a=0$. (b)~GQSP~\cite{Motlagh2024}: $d$ applications of $U_c$ controlled on $\ket{0}_a$ (open circles), interleaved with $SU(2)$ rotations of the ancilla. Moving packets use the time-split kick of Eq.~\eqref{eq:split} in place of the single kick layer.}
\label{fig:circuit}
\end{figure*}

The filter is applied with generalized quantum signal processing~\cite{Motlagh2024}. With the signal $U_c=e^{-i\tau(H-c)}$, where $c$ is an energy offset (in our circuit, the coefficient of the identity in the Pauli Hamiltonian, so that $U_c$ is what the product formula implements), $d$ applications of $U_c$ controlled on an ancilla $a$, interleaved with $SU(2)$ rotations of $a$, implement $P(U_c)$ in the $a=0$ block for any complex polynomial $P(z)=\sum_{k=0}^dp_kz^k$ with $|P(z)|\le1$ on the unit circle; see Fig.~\ref{fig:circuit}. Related constructions with a restricted polynomial class include quantum eigenvalue transformation of unitaries~\cite{Dong2022} and quantum signal processing~\cite{LowChuang2017,LowChuang2019,Gilyen2019,Martyn2021}. For even $d$ we choose
\begin{equation}
  P(z) = z^{d/2}R(z),\qquad R\big(e^{-i\tau(E-c)}\big)\simeq \kappa\,F(E-E_0),
  \label{eq:poly}
\end{equation}
where $R(z)=\sum_{|k|\le d/2}r_kz^k$ is a truncated Fourier series of the window and $\kappa\le1$ a normalization that keeps $|P|\le1$. The factor $z^{d/2}$ is undone by $d/2$ uncontrolled applications of $U_c^\dagger$. Postselecting $a=0$ then applies $\kappa F(H-E_0)$ up to Fourier approximation and possible aliasing errors (Appendix~\ref{app:gqsp}). The quantity that matters is the norm of the selected branch, which we always compute directly. The factor $\kappa^2$ is close to one when the truncated series overshoots the window only slightly.

The time-sampled LCU realizes \emph{the same} Fourier series with normalization $1/\sum_k|r_k|$, which is never better than $1/\sup|R|$ and is equal to it only in special cases, for example when all $r_k$ are nonnegative. For our windows the ratio $(\sum_k|r_k|/\sup|R|)^2$ approaches $3$--$4$ once the series has converged, but it is close to one at low degree (Sec.~\ref{sec:filtercost}). The GQSP filter uses a single ancilla, whereas a straightforward time address for the $d+1$ terms of the LCU takes $\lceil\log_2(d+1)\rceil$ qubits. As implemented, it uses $d$ controlled forward evolutions and $d/2$ uncontrolled inverse evolutions, of total duration $3d\tau/2$; the largest Fourier time in $R$ is $d\tau/2$.

The combined state is
\begin{align}
  \ket{\Psi_{\rm kick}}&\propto F(H-E_0)\,\sin(\theta G)\,\Om, \nonumber\\
  \rkick(\theta)&=\big\|F(H-E_0)\sin(\theta G)\Om\big\|^2 ,
  \label{eq:ours}
\end{align}
and we choose $\theta$ to maximize $\rkick$, unless stated otherwise.

\subsection{A lower bound and the Poisson model}
\label{sec:poisson}

How large can $\theta$ be made? For a Hermitian generator write $X=G/\langle G^2\rangle^{1/2}$ and $s=\theta\langle G^2\rangle^{1/2}$, and define the window weight and the sixth moment of the normalized source,
\begin{equation}
  \eta=\frac{\|FG\Om\|^2}{\langle G^2\rangle},\qquad \mu_6=\braket{\Omega|X^6|\Omega}.
  \label{eq:eta_mu}
\end{equation}

\begin{proposition}
\label{prop:bound}
Let $G$ be Hermitian with $0<\langle G^2\rangle<\infty$ and $\mu_6<\infty$, let $\|F\|\le1$ and $\eta>0$, and let $s\neq0$ satisfy $\delta=s^2\sqrt{\mu_6}/(6\sqrt{\eta})<1$. Then the odd kick followed by the filter succeeds with probability
\begin{equation}
  \rkick \;\ge\; s^2\,\eta\,(1-\delta)^2,
  \label{eq:bound}
\end{equation}
and its output has infidelity at most $\delta^2$ with respect to the reference state, Eq.~\eqref{eq:target}.
\end{proposition}
The proof (Appendix~\ref{app:poisson}) uses only $|\sin y-y|\le|y|^3/6$ and the spectral theorem. Choosing $s^2=6\delta\sqrt{\eta/\mu_6}$ at fixed $\delta$ gives a success probability of at least
\begin{equation}
  \rkick\;\ge\;6\delta(1-\delta)^2\,\frac{\eta^{3/2}}{\sqrt{\mu_6}}
  \label{eq:bound_delta}
\end{equation}
with guaranteed fidelity $1-\delta^2$. This is a lower bound; it implies neither equality nor any monotonic dependence on the volume. A uniform lower bound $\eta\ge\eta_0>0$ and a uniform upper bound $\mu_6\le M_6$ therefore imply a success probability at fixed accuracy that is bounded below independently of the packet volume. The two conditions are independent hypotheses. A short correlation length by itself ensures neither a nonzero response of the source nor appreciable weight inside a chosen window, so $\eta\ge\eta_0$ has to be checked for every source and window. For $\mu_6$ a simple sufficient condition exists:

\begin{proposition}
\label{prop:cumulant}
Let the $\Ocal(x)$ be Hermitian, mutually commuting, and centered, $\braket{\Omega|\Ocal(x)|\Omega}=0$, and let $g$ be real and nonzero. Denote by $\kappa(x_1,\ldots,x_j)$ their connected vacuum correlators (joint cumulants) and suppose that $K_j=\sup_{x_1}\sum_{x_2,\ldots,x_j}|\kappa(x_1,\ldots,x_j)|<\infty$ for $j=3,4,6$ and that $\langle G^2\rangle\ge c\,\|g\|_2^2$ with $c>0$. Then, with $r=\|g\|_\infty/\|g\|_2$,
\begin{equation}
  \mu_6\;\le\;15+\Big(\frac{15K_4}{c^2}+\frac{10K_3^2}{c^3}\Big)r^2+\frac{K_6}{c^3}\,r^4 .
  \label{eq:mu6_bound}
\end{equation}
\end{proposition}
Since $r\le1$, $\mu_6$ is then bounded uniformly in the packet, and it approaches the Gaussian value $15$ for broad packets, $r\to0$. The proof is in Appendix~\ref{app:poisson}. We do not claim that our open, Gauss-law-reduced chains satisfy these hypotheses uniformly; we check $\eta$ and $\mu_6$ numerically in Sec.~\ref{sec:res_poisson}. Neither proposition locates the optimum.

To estimate the optimum we use a model. Suppose $G$ were linear in the ladder operators of free bosons, $G=\sum_\alpha(c_\alpha b_\alpha+c_\alpha^*b_\alpha^\dagger)$, acting on their Fock vacuum. Then $e^{i\theta G}\Om$ is a multimode coherent state~\cite{Glauber1963}, the number of quanta is Poisson distributed with mean $\bar n=\theta^2\langle G^2\rangle$, and the one-quantum components of $\sin(\theta G)\Om$ and $e^{i\theta G}\Om$ differ only by a factor $i$, which is irrelevant for probabilities. If, in addition, the filter passes only the one-quantum sector and rejects the higher odd sectors, then
\begin{equation}
  \rkick(\theta)\simeq\|FG\Om\|^2\,\theta^2\,e^{-\theta^2\langle G^2\rangle},
  \label{eq:poisson}
\end{equation}
which is maximal at $\theta_*^2=1/\langle G^2\rangle$, where $\rkick^{\max}\simeq\eta/e$. Neither $\Seff$ nor $C$ appears. Dividing by Eq.~\eqref{eq:rho_lcu} gives
\begin{equation}
  \frac{\rkick^{\max}}{\rsp}\simeq\frac{C^2\|g\|_1^2}{e\,\langle G^2\rangle}\simeq\frac{C^2\,\Seff}{e\,\chi_\Ocal},
  \label{eq:gain}
\end{equation}
where, for a centered interpolator and a packet much wider than the correlation length, $\langle G^2\rangle\simeq\|g\|_2^2\chi_\Ocal$ with the equal-time susceptibility
\begin{equation}
  \chi_\Ocal=\sum_{r}\braket{\Omega|\Ocal(0)\Ocal(r)|\Omega}_c .
  \label{eq:chi}
\end{equation}
An interacting vacuum is not Gaussian, and composite sources are not linear, so Eq.~\eqref{eq:poisson} is a model, not a theorem, and neither proposition fixes its optimum $\eta/e$. Its small-angle limit is exact: with $v$ and $u$ as in Eq.~\eqref{eq:orders},
\begin{equation}
  \rkick(\theta)=\theta^2\|v\|^2-\tfrac13\theta^4\,{\rm Re}\braket{v|u}+\order(\theta^6),
  \label{eq:expand}
\end{equation}
so the coefficient of $\theta^2$ is exactly $\|FG\Om\|^2$, while the Poisson model replaces the local slope ${\rm Re}\braket{v|u}/(3\|v\|^2)$ by $\langle G^2\rangle$. At the predicted optimum, $\theta^2\langle G^2\rangle=1$, the expansion has no small parameter, so we treat $\eta/e$ as an estimate whose accuracy is measured in Sec.~\ref{sec:res_poisson}.

\subsection{Moving packets: the time-split kick}
\label{sec:split}

A packet with momentum $k$ needs $g(x)=|g(x)|e^{ik(x-x_0)}$, where $x_0$ is the phase origin. The operator $G_k=\sum_x g(x)\Ocal(x)$ is then not Hermitian, and $e^{i\theta G_k}$ is not unitary. Its Hermitian part, $C_k=\sum_x|g(x)|\cos[k(x-x_0)]\Ocal(x)$, creates a superposition of momenta $\pm k$. To select $+k$ one needs the conjugate combination $S_k=\sum_x|g(x)|\sin[k(x-x_0)]\Ocal(x)$ with an extra factor $i$ on one-particle states. An obvious candidate is $\dot S_k/E_k$, where $\dot S=i[H,S]$, since $\braket{p|\dot S|\Omega}=i(E_p-E_0)\braket{p|S|\Omega}$. The commutator, however, amplifies the high-energy content of $S_k\Om$ by $E/E_k$, which degrades the success probability. We use instead
\begin{align}
  K_k(\theta) &= e^{i\theta C_k}\;e^{i\theta S_k(\tau)/2}\;e^{-i\theta S_k(-\tau)/2}, \label{eq:split}\\
  S_k(t)&=e^{iHt}S_ke^{-iHt},\qquad \tau=\frac{\pi}{2E_k},\nonumber
\end{align}
where $E_k$ is the packet energy measured from the vacuum. Its linear term is $i\theta[C_k+\tfrac12(S_k(\tau)-S_k(-\tau))]$. In the energy eigenbasis, with $e_n=E_n-E_0$, the odd branch defined below is
\begin{align}
  Q_k(\theta)&\equiv\frac{K_k(\theta)-K_k(-\theta)}{2i}=\theta D_k+\order(\theta^3),\nonumber\\
  (D_k)_{mn}&=(C_k)_{mn}+i\sin[(e_m-e_n)\tau]\,(S_k)_{mn}.
  \label{eq:Dk}
\end{align}
On the vacuum, $n=0$, the sine is $\sin(e_m\tau)$, which equals one at $e_m=E_k$ up to $\order\big((e_m-E_k)^2\tau^2\big)$, so $D_k\Om$ reproduces the one-particle amplitudes $\braket{p|G_k|\Omega}$ near the selected energy. Unlike the commutator, the multiplier satisfies $|\sin|\le1$ and therefore does not amplify the high-energy part of $S_k\Om$. Away from the selected transfer, however, the sine can change both the size and the sign of the $S_k$ term, and a bound on the multiplier implies no general bound on its interference with $C_k$ or on the finite-angle product of the three factors. In terms of $G_k=C_k+iS_k$ and $\Sigma_{mn}=\sin[(e_m-e_n)\tau]$, Eq.~\eqref{eq:Dk} reads $(D_k)_{mn}=\tfrac12[(1+\Sigma_{mn})(G_k)_{mn}+(1-\Sigma_{mn})(G_k^\dagger)_{mn}]$. Where $\Sigma=1$ the kick reproduces $G_k$; where $\Sigma\neq1$ it adds a remainder built from $G_k^\dagger$, whose smearing has the opposite phase gradient. Moving the phase origin by $\delta$ multiplies $G_k$ by the constant phase $e^{-ik\delta}$. This leaves the linear state $G_k\Om$, and every filtered version of it, unchanged up to an overall phase, but it rotates the remainder relative to the main term by $e^{2ik\delta}$. For $k\ne0$, shifting $x_0$ by $\pi/|k|$ reverses both generators, interchanges $K_k(\theta)$ and $K_k(-\theta)$, and sends $Q_k(\theta)$ to $-Q_k(\theta)$. The odd-branch probability and normalized ray thus have period $\pi/|k|$, whereas the target does not depend on $x_0$ at all.

The kick requires three evolutions, $e^{iH\tau}e^{i\theta S_k/2}e^{-2iH\tau}e^{-i\theta S_k/2}e^{iH\tau}$, of total duration $4\tau\simeq7$ lattice units in our model. Coupling only the kick layers to $Z_b$, as in Eq.~\eqref{eq:odd}, selects $Q_k(\theta)$. Since the factors do not commute and $K_k(-\theta)\neq K_k(\theta)^\dagger$, this is not $\sin$ of a single operator, and it agrees with $\theta D_k$ only at first order. We therefore test its higher orders, the interference effects noted above, and its dependence on $x_0$ numerically (Secs.~\ref{sec:res_moving} and~\ref{sec:res_two}). In an implementation $E_k$ can be estimated from the energy of a prepared single packet; we test the sensitivity to errors in $E_k$ in Sec.~\ref{sec:res_moving}.

\subsection{Two packets}
\label{sec:twopk}

The Haag--Ruelle two-particle state $a^\dagger_Aa^\dagger_B\Om$ involves the creation operator $a^\dagger_A$ acting on a one-particle state. Inserting a resolution of the identity, with $e_n=E_n-E_0$ as before, our finite-volume reference is
\begin{equation}
  (T_{AB})_m=\sum_n F(e_m-e_n)\,(G_A)_{mn}\,F(e_n)\,(G_B)_{n0}:
  \label{eq:Tref}
\end{equation}
the second filter acts on the \emph{energy transferred} by $G_A$, which the time-sampled LCU of Ref.~\cite{Turco2025} implements automatically. In infinite volume, for well-separated packets with disjoint velocity supports, the ordering of $A$ and $B$ becomes irrelevant; in a finite box it need not, and we quantify the difference between $T_{AB}$ and $T_{BA}$. We compare two kick-and-filter protocols:
\begin{enumerate}
\item In the \emph{sequential} protocol, we prepare packet $B$ as in Eq.~\eqref{eq:ours} and postselect. We then apply the odd kick of $A$ followed by the shifted filter $F_2$ of Eq.~\eqref{eq:EB} and postselect again. The success probability is the product of the two.
\item In the \emph{global} protocol, both odd kicks act on the vacuum, followed by a single shifted filter.
\end{enumerate}
Both protocols, and the linear controls below, use the same fixed packet energies, measured from the vacuum on the filtered \emph{linear} packets,
\begin{align}
  \ket{\phi_J}&=F_1G_J\Om,\qquad E_J=\frac{\braket{\phi_J|H-E_0|\phi_J}}{\braket{\phi_J|\phi_J}},\nonumber\\
  F_2&=F(H-E_0-E_B),
  \label{eq:EB}
\end{align}
with $F_1=F(H-E_0)$ and $J=A,B$. The energies $E_A$ and $E_B$ also set the delays $\tau_J=\pi/(2E_J)$ of the time-split kicks, Eq.~\eqref{eq:split}. They are not re-estimated from the prepared kick states, and they are held fixed throughout every angle scan. The shifted filter coincides with the energy-transfer filter for a sharp energy of packet $B$, and approximately on a flat passband; the global protocol additionally omits the first filter $F(e_n)$. To separate these filtering approximations from the kicks themselves, we evaluate the same two filtering protocols with the linear operators $G_A$ and $G_B$ in place of the kicks. These \emph{linear controls} are also spatial-LCU benchmarks with matched filters. If the common phase origin of $g_A$ and $g_B$ moves by $\delta$, then $G_A$ and $G_B$ acquire the constant phases $e^{\mp ik\delta}$, with $k=k_A=-k_B$. The reference, the linear controls and the energies of Eq.~\eqref{eq:EB} are unchanged, but the kicks are not (Sec.~\ref{sec:split}).

Each protocol has two angles. With $F_1$ and $F_2$ as in Eq.~\eqref{eq:EB} and the odd branches $Q_J$ of Eq.~\eqref{eq:Dk}, the unnormalized sequential output is $w=F_2Q_A(\theta_A)F_1Q_B(\theta_B)\Om$, whose norm squared is the product of the two success probabilities, and the global output is $F_2Q_A(\theta_A)Q_B(\theta_B)\Om$. Since $Q_J(\theta)=\theta D_J+\order(\theta^3)$, the normalized outputs approach three different weak-angle limits, depending on how the angles are taken to zero:
\begin{align}
  w_{\rm global}&\propto F_2D_AD_B\Om &&(\theta_A,\theta_B\to0),\nonumber\\
  w_{\rm seq}&\propto F_2D_AF_1D_B\Om &&(\theta_A,\theta_B\to0),\label{eq:limits}\\
  w_{\rm seq,fixed}&\propto F_2D_AF_1Q_B(\theta_B^*)\Om &&(\theta_A\to0).\nonumber
\end{align}
In the global expression the intermediate states of $B$ span the whole sector. The success probability vanishes in all three limits; they serve to separate the cost of finite angles from that of the filtering protocol.

\section{Model and numerical setup}
\label{sec:model}

\subsection{Lattice Schwinger model}

We consider quantum electrodynamics in $1+1$ dimensions~\cite{Schwinger1962,Coleman1976} with Kogut--Susskind staggered fermions~\cite{KogutSusskind1975,Banks1976,Susskind1977} on $N$ sites with open boundaries. We eliminate the gauge field with Gauss's law, without a background field, and work in lattice units, $a=1$:
\begin{align}
  H &= \frac12\sum_{n=0}^{N-2}\big(\chi_n^\dagger\chi_{n+1}+{\rm h.c.}\big) + m\sum_{n=0}^{N-1}(-1)^n\chi_n^\dagger\chi_n
     \nonumber\\
    &\quad+ \frac{g^2}{2}\sum_{n=0}^{N-2}L_n^2, \nonumber\\
  L_n &= \sum_{j\le n}\Big[\chi_j^\dagger\chi_j-\tfrac{1-(-1)^j}{2}\Big].
  \label{eq:H}
\end{align}
After a Jordan--Wigner transformation~\cite{JordanWigner1928}, with $\chi_n^\dagger\chi_n=(1-Z_n)/2$, the hopping becomes $\frac14\sum_n(X_nX_{n+1}+Y_nY_{n+1})$ and the electric energy a long-range $ZZ$ interaction. We work in the zero-charge sector, with $N/2$ fermions, whose dimension is $\binom{N}{N/2}$: $924$, $12\,870$, $184\,756$, and $2\,704\,156$ for $N=12$, $16$, $20$, and $24$. The default couplings are $(m,g)=(0.25,0.5)$. For $N=24$ the lowest gap on the open chain is $M=0.806$, and the rule of Sec.~\ref{sec:interp} places a candidate threshold of the next species at $M_2=1.145$; $M$ is the lowest standing-wave level of the lightest-meson band, not an infinite-volume rest mass. In the continuum at zero background field the lightest stable meson of the massive Schwinger model is odd under charge conjugation, and a second, heavier stable state is even~\cite{Coleman1976,Hamer1997,Banuls2013}. The Hamiltonian commutes with particle--hole conjugation combined with reflection of the chain, which we use to classify levels.

\subsection{Interpolators, packets, and filter}
\label{sec:interp}

A unit cell consists of the sites $(2j,2j+1)$, $j=0,\ldots,N/2-1$. We use three gauge-invariant bilinears on each cell; after elimination of the gauge links they take the form
\begin{align}
  \Ocal_1(j)&=n_{2j}-n_{2j+1}=\tfrac12\big(Z_{2j+1}-Z_{2j}\big),\nonumber\\
  \Ocal_2(j)&=\chi^\dagger_{2j}\chi_{2j+1}+{\rm h.c.}=\tfrac12\big(X_{2j}X_{2j+1}+Y_{2j}Y_{2j+1}\big),\label{eq:interp}\\
  \Ocal_3(j)&=i\big(\chi^\dagger_{2j}\chi_{2j+1}-{\rm h.c.}\big)=\tfrac12\big(Y_{2j}X_{2j+1}-X_{2j}Y_{2j+1}\big),\nonumber
\end{align}
each with Pauli one-norm $C=1$. Operators on different cells commute. Unless stated otherwise we use $\Ocal_3$, the intra-cell current, which has $\braket{\Omega|\Ocal_3|\Omega}=0$. The generators built from $\Ocal_1$ and $\Ocal_2$ have nonzero vacuum expectation values; we use them uncentered unless stated otherwise. Packets have Gaussian profiles $g(j)=\exp[-(j-j_c)^2/2\sigma^2]\,e^{ik(x_j-x_0)}$, where $\sigma$ is measured in cells, $x_j=2j$, and the momentum label $k$ is in inverse sites. When we fit levels to a dispersion we use the cell wave number $q=2k$. Stationary packets are centered at $j_c=\lfloor N/4\rfloor$ and single moving packets at $j_c=3$; we take $x_0=0$ except in the phase tests of Secs.~\ref{sec:res_moving} and~\ref{sec:res_two}.

The filter is the smooth window
\begin{equation}
  F(\lambda)=\tfrac12\Big[\mathrm{erf}\Big(\frac{\lambda-\lambda_{\rm lo}}{w}\Big)-\mathrm{erf}\Big(\frac{\lambda-\lambda_{\rm hi}}{w}\Big)\Big],
  \label{eq:window}
\end{equation}
with $\lambda=E-E_0$, $\lambda_{\rm lo}=M/2$, $\lambda_{\rm hi}=M_2-3w$, and edge width $w=M/40$. At $M_2$ the window is $F\simeq\tfrac12\,{\rm erfc}(3)=1.1\times10^{-5}$. Here $M_2$ is a candidate threshold for the next species, defined by a rule: it is the lowest level above the first excited state that carries more than $1\%$ of $\|G_1\Om\|^2$, where $G_1$ is the uncentered $\Ocal_1$ source with a Gaussian envelope centered at cell $(N/2-1)/2$ with width $N/8$ cells, and the norm includes the vacuum component. The selected level does not change for thresholds between $0.3\%$ and $3\%$ at $N=16$ and between $0.1\%$ and $3\%$ at $N=20$; at $10\%$ no level qualifies, because the vacuum component dominates the uncentered norm. For the centered source, $G_1-\braket{\Omega|G_1|\Omega}$, the same level is selected for thresholds between $1\%$ and $10\%$ at $N=16$ and between $0.3\%$ and $10\%$ at $N=20$; lower thresholds pick up a band level of the lightest meson, to which $\Ocal_1$ couples weakly. Section~\ref{sec:res_single} characterizes the levels inside the window.

\subsection{Numerical methods}

States are represented in the zero-charge sector, where the Hamiltonian is a sparse matrix of dimension up to $2.7\times10^6$. The vacuum and the lowest levels are computed with implicitly restarted Lanczos (ARPACK~\cite{ARPACK} via SciPy~\cite{SciPy2020}, tolerance $10^{-11}$): usually $24$ levels for single packets ($16$ for the $N=24$ moment calculation) and $88$ ($N=16$) or $120$ ($N=20$) levels for two packets. Filters are applied by spectral projection onto this truncated low-energy basis. Above its upper edge the window decreases monotonically, and we check that it is below $10^{-9}$ at the highest computed level, also when shifted by $E_B$; this bounds the omitted tail for a single filter applied to a normalized input. In the energy-transfer sum of Eq.~\eqref{eq:Tref}, intermediate levels with $F(e_n)<10^{-12}$ are dropped. Kicks, and the time evolutions of single and moving packets, use the scaled truncated-Taylor action of the matrix exponential of Al-Mohy and Higham~\cite{AlMohy2011}. For two packets, the time evolutions inside the time-split kicks use a Chebyshev--Bessel expansion of $e^{iHt}$ on a Gershgorin enclosure of the spectrum, with a check that the last four coefficient magnitudes are below $10^{-17}$; it agrees with the Taylor method to $3\times10^{-15}$ per odd kick. Two-packet states are evolved in time by spectral phases in the computed basis, after checking that they lie in it (residual below $10^{-8}$). The angle $\theta$ is optimized on $[0.05,\pi/2]$ by a ten-point grid followed by bounded scalar refinement around the best grid point, with tolerance $10^{-3}$. For two packets we first optimize the two single-packet angles $\theta_A^*$ and $\theta_B^*$. The global protocol is then scanned and optimized along the common scale $(\theta_A,\theta_B)=s(\theta_A^*,\theta_B^*)$, $s\in[0.05,1.5]$; the sequential protocol is evaluated on the same ray and on a grid of independent scales $(s_A,s_B)\in[0.05,1.2]^2$ in steps of $0.05$. Because the second kick acts linearly on the few filtered levels of the first stage, this grid is evaluated exactly from one matrix per $\theta_A$; a grid point agrees with direct evaluation to $10^{-15}$. Weak-angle limits are Richardson extrapolations from scale factors $0.02$, $0.01$, and $0.005$; the extrapolations on successive pairs of scales agree to better than $2\times10^{-9}$. The fidelity is $F_{\rm id}=|\braket{\Psi_{\rm ref}|\Psi_{\rm kick}}|^2$; we write it simply as $F$ in the figures and denote the infidelity by $1-F$.

\section{Results}
\label{sec:results}

\subsection{Single packets at rest}
\label{sec:res_single}

\begin{figure*}[t]
  \centering
  \includegraphics[width=\textwidth]{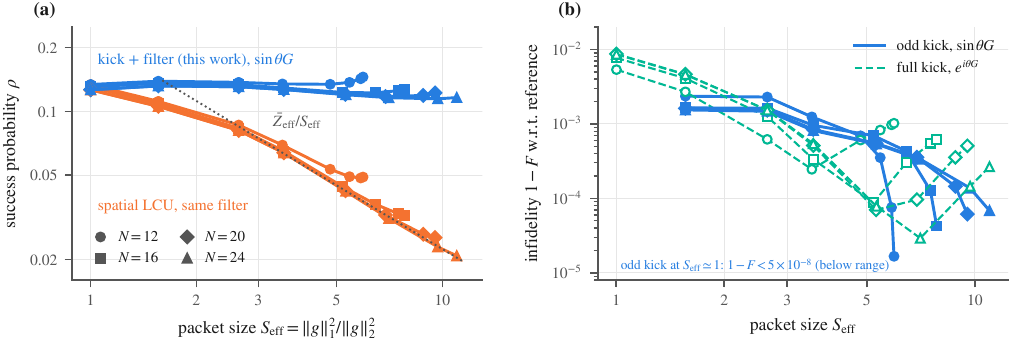}
  \caption{Single packets at rest ($k=0$, $\Ocal_3$, $(m,g)=(0.25,0.5)$). (a)~Success probability versus effective packet size $\Seff$ for $N=12,16,20,24$ (markers): spatial LCU with the same filter, Eq.~\eqref{eq:rho_lcu} (orange), and odd kick plus filter at the optimal angle (blue). The dotted line is $\bar Z_{\rm eff}/\Seff$, with $\bar Z_{\rm eff}$ the mean of $\Zeff$ over the $N=24$ points with $\Seff>3$. (b)~Infidelity with respect to the reference state, Eq.~\eqref{eq:target}, for the odd kick $\sin\theta G$ (blue, solid) and the full kick $e^{i\theta G}$ (green, dashed, open markers), each at the angle that maximizes its success probability. The odd-kick points at $\sigma=0.25$ ($\Seff\simeq1$), with infidelities of $2.8\times10^{-8}$--$4.2\times10^{-8}$, lie below the plotted range; all full-kick points are shown.}
  \label{fig:scaling}
\end{figure*}

Figure~\ref{fig:scaling}(a) compares the success probabilities of the two methods as functions of the packet size, for $N=12$--$24$ and widths $\sigma=0.25$--$4$ cells. The spatial LCU probability follows $\Zeff/\Seff$ and falls from $0.13$ to $0.021$. The kick-and-filter probability stays between $0.115$ and $0.145$ for all lattice sizes; at $N=24$ it varies between $0.115$ and $0.132$, with a shallow maximum at small widths. At $N=24$ and $\Seff=11$ the gain is $5.6$, and over the tested range it grows approximately linearly with $\Seff$. The widest packets are truncated by the box ($\Seff=11.0$ of $12$ cells at $\sigma=4$), so a large-volume test would need lattices with correlation length $\ll\sigma\ll N$. Table~\ref{tab:single} lists the $N=24$ data. The optimal angle decreases from $\pi/2$ for a single cell, where the odd kick coincides with the LCU, to $\theta_*=0.45$ for the widest packet.

The price in fidelity is small; see Fig.~\ref{fig:scaling}(b). Over all $32$ runs the fidelity of the odd kick with the reference state is at least $0.9976$; at $N=24$ its infidelity decreases from $1.5\times10^{-3}$ to $7\times10^{-5}$ as the packet widens, and for the single-cell packets, $\sigma=0.25$, it is $2.8\times10^{-8}$--$4.2\times10^{-8}$. The full kick $e^{i\theta G}$, optimized separately, has infidelities between $3\times10^{-5}$ and $8.7\times10^{-3}$, largest for the narrowest packets, consistent with its first-order distortion, Eq.~\eqref{eq:orders}. For a single packet both are small; for two packets the difference matters.

The levels inside the window are consistent with a single band. Let $P_1$ project onto the levels below $M_2$, excluding the vacuum. At $N=16$ these five levels, and at $N=20$ six levels, fit a single dispersion $E(q)=[a+b\sin^2(q/2)]^{1/2}$ at the standing-wave cell wave numbers $q_j=j\pi/(N/2+1)$ to within $7.5\times10^{-3}$, and they alternate in their particle--hole--reflection quantum number as standing waves should. We interpret them as the lowest part of the lightest-meson band. For the $\sigma=2$ reference at $N=16$, the weight outside $P_1$ is $\|(1-P_1)FG\Om\|^2/\|FG\Om\|^2=2.5\times10^{-11}$, and the window discards $0.46\%$ of the weight of $G\Om$ inside $P_1$, almost entirely on the band level closest to $M_2$. Because $P_1$ is defined by the same threshold $M_2$ that sets the window, the first number verifies the energy selectivity of the window relative to this subspace; it does not establish the particle content independently. The second number refers to one static packet; for moving packets the discarded band weight grows with $k$ (Sec.~\ref{sec:res_moving}).

\begin{table}[b]
\caption{Single packets at rest for $N=24$ (dimension $2.7\times10^6$). $\rsp$ is the spatial LCU probability with the same filter, Eq.~\eqref{eq:rho_lcu}; $\rkick$ and $\theta_*$ refer to the odd kick plus filter, Eq.~\eqref{eq:ours}.}
\label{tab:single}
\begin{ruledtabular}
\begin{tabular}{ccccccc}
\multicolumn{1}{c}{$\sigma$} & \multicolumn{1}{c}{$\Seff$} & \multicolumn{1}{c}{$\rsp$} & \multicolumn{1}{c}{$\rkick$} & \multicolumn{1}{c}{gain} & $1-F$ & \multicolumn{1}{c}{$\theta_*$}\\
\colrule
0.25 & 1.00 & 0.1263 & 0.1264 & 1.00 & $3\times10^{-8}$ & 1.57\\
0.5  & 1.56 & 0.1056 & 0.1318 & 1.25 & $1.5\times10^{-3}$ & 1.39\\
0.75 & 2.64 & 0.0813 & 0.1308 & 1.61 & $1.5\times10^{-3}$ & 1.08\\
1.0  & 3.54 & 0.0637 & 0.1269 & 1.99 & $8.1\times10^{-4}$ & 0.91\\
1.5  & 5.32 & 0.0420 & 0.1199 & 2.86 & $5.4\times10^{-4}$ & 0.73\\
2.0  & 7.04 & 0.0313 & 0.1160 & 3.71 & $3.4\times10^{-4}$ & 0.63\\
3.0  & 9.70 & 0.0229 & 0.1146 & 5.00 & $1.4\times10^{-4}$ & 0.51\\
4.0  & 10.99 & 0.0208 & 0.1162 & 5.59 & $6.8\times10^{-5}$ & 0.45\\
\end{tabular}
\end{ruledtabular}
\end{table}

\subsection{Lower bound, Poisson model, and gain formula}
\label{sec:res_poisson}

\begin{figure*}[t]
  \centering
  \includegraphics[width=\textwidth]{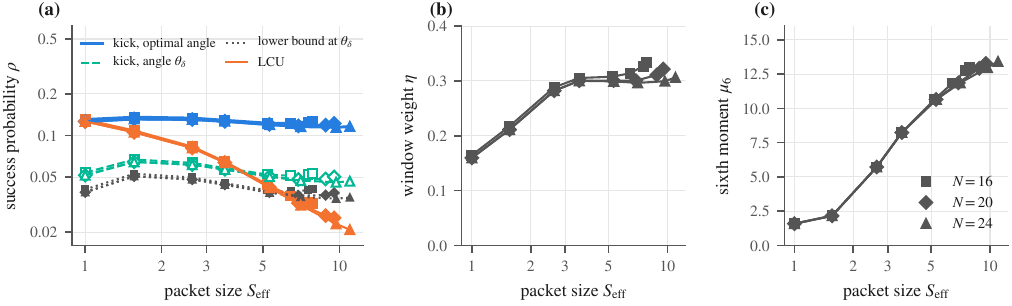}
  \caption{Rigorous lower bound, Proposition~\ref{prop:bound}, for static $\Ocal_3$ packets at $N=16$ (squares), $20$ (diamonds), and $24$ (triangles). (a)~Success probability of the odd kick plus filter at the optimal angle (blue), at the angle $\theta_\delta$ for which $\delta=0.2$ (green, dashed, open), and the lower bound $s^2\eta(1-\delta)^2$ guaranteed at $\theta_\delta$ together with infidelity at most $\delta^2=0.04$ (gray, dotted); the guaranteed values range from $0.0349$ to $0.0529$. The spatial LCU probability is shown for comparison (orange). (b)~Window weight $\eta$ and (c)~sixth moment $\mu_6$ of the normalized source, Eq.~\eqref{eq:eta_mu}.}
  \label{fig:bound}
\end{figure*}

Figure~\ref{fig:bound} tests Proposition~\ref{prop:bound} for $N=16$, $20$, and $24$. The window weight $\eta$ rises from $0.16$ for a single cell to $0.30$--$0.33$ for $\sigma\ge1$, and the sixth moment $\mu_6$ grows to $13$--$13.4$ at the largest widths, approaching the Gaussian value $15$ from below in these data. For uniform $K_j$ and $c>0$, the proof of Proposition~\ref{prop:cumulant} implies that $\mu_6$ converges to $15$ as $r=\|g\|_\infty/\|g\|_2\to0$, with no prescribed sign for the deviation. Both $\eta$ and $\mu_6$ depend very little on $N$. With $\delta=0.2$ the bound guarantees, for every width at these three sizes, a success probability between $0.0349$ and $0.0529$ with infidelity at most $0.04$. At the same angle, the actual success probability is $0.046$--$0.067$ and the actual infidelity is below $7\times10^{-5}$. (At $N=12$, not shown, the bound lies between $0.042$ and $0.055$ and the infidelity reaches $1.0\times10^{-4}$.) For the three sizes in Fig.~\ref{fig:bound}, the optimized success probability is $2.57$--$3.28$ times the bound, at fidelities that are still above $0.997$. That high fidelity is a numerical observation: the guarantee $1-\delta^2$ of the proposition is far weaker and does not by itself explain it.

\begin{figure*}[t]
  \centering
  \includegraphics[width=\textwidth]{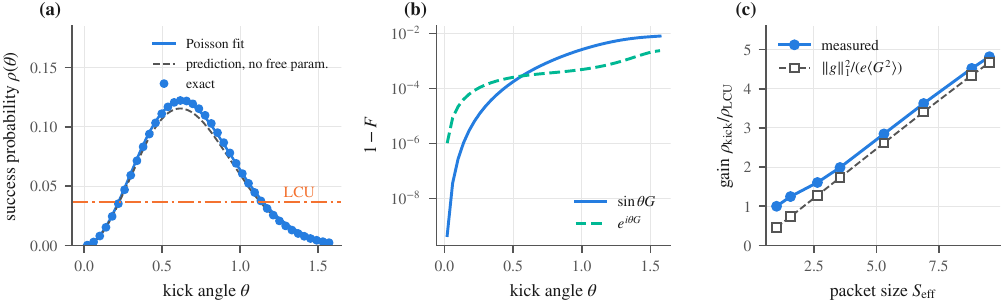}
  \caption{Angle dependence ($N=16$, $\sigma=2$). (a)~Success probability of the odd kick plus filter as a function of the kick angle (dots), the fit $A\theta^2e^{-B\theta^2}$ (solid), and the Poisson model, Eq.~\eqref{eq:poisson}, with no free parameter (dashed). The horizontal line marks the spatial LCU probability. (b)~Infidelity with respect to the reference state for the odd and the full kick. (c)~Gain $\rkick/\rsp$ versus packet size at $N=20$: measured (circles) and the estimate $\|g\|_1^2/(e\langle G^2\rangle)$ of Eq.~\eqref{eq:gain} (squares).}
  \label{fig:poisson}
\end{figure*}

Figure~\ref{fig:poisson}(a) shows the full dependence on the kick angle for $N=16$ and $\sigma=2$. A fit of $A\theta^2e^{-B\theta^2}$ over $0<\theta\le\pi/2$ gives $A=0.861$ and $B=2.606$, whereas the exact small-angle coefficients of Eq.~\eqref{eq:expand} are $\|FG\Om\|^2=0.828$ and a local slope of $2.439$, compared with $\langle G^2\rangle=2.635$ in the Poisson model. The fitted parameters thus describe the finite range of angles; they do not renormalize the exact coefficient at $\theta\to0$. The measured maximum, $0.122$, is within $6\%$ of the estimate $\eta/e=0.116$ and more than three times the LCU value, $0.036$. Figure~\ref{fig:poisson}(b) shows the infidelity, which grows as $\theta^4$ for the odd kick and is $4\times10^{-4}$ at the optimum. Figure~\ref{fig:poisson}(c) compares the measured gain for the static $\Ocal_3$ scan at $N=20$ with Eq.~\eqref{eq:gain}, evaluated with the exact $\langle G^2\rangle$. The relative deviation is $3$--$13\%$ for $\sigma\ge1$ and grows to $21$--$54\%$ for $\sigma<1$, where the formula underestimates the gain. For $\sigma\ge1$ the packet-weighted ratio $\langle G^2\rangle/\|g\|_2^2$ is close to $0.75$; this is a finite-volume proxy for $\chi_{\Ocal_3}$, not an infinite-lattice sum.

\subsection{Varying the lattice spacing}

\begin{figure}[t]
  \centering
  \includegraphics[width=\columnwidth]{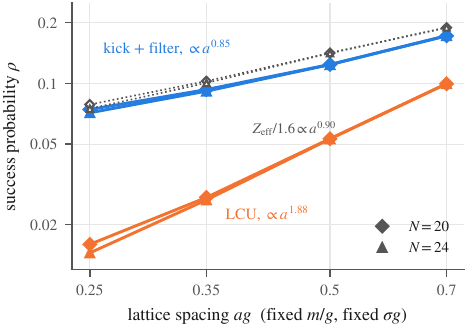}
  \caption{Success probability versus lattice spacing at fixed bare $m/g=0.5$ and fixed physical packet width $2(ag)\sigma=1.2$, for $N=20$ (diamonds) and $N=24$ (triangles). The exponents are effective power-law fits to the four $N=24$ points. The gray dotted curve is the effective overlap $\Zeff$, divided by $1.6$ for display.}
  \label{fig:ascan}
\end{figure}

Reference~\cite{Turco2025} emphasizes that the LCU success probability vanishes polynomially in the lattice spacing. We vary $ag\in\{0.7,0.5,0.35,0.25\}$ at fixed bare $m/g=0.5$ and fixed physical width, $2(ag)\,\sigma=1.2$ with $\sigma$ in cells (the factor $2$ converts cells to sites), so that the width in lattice units grows as $1/a$. The meson mass in physical units stays at $M/g=1.60$--$1.65$. Figure~\ref{fig:ascan} shows the result. Power-law fits to the four points give effective exponents $\rsp\propto a^{1.88}$ ($a^{1.79}$ for $N=20$), $\Zeff\propto a^{0.90}$ ($a^{0.86}$), and $\rkick\propto a^{0.85}$ ($a^{0.81}$). In this range the kick-and-filter probability therefore follows $\Zeff$, while the LCU probability carries the additional factor $1/\Seff\propto a$. The gain at $N=24$ grows from $1.7$ at $ag=0.7$ to $4.9$ at $ag=0.25$, and the fidelity exceeds $0.994$ throughout.

These are effective exponents, not continuum limits, and the scan supports no conclusion about the continuum limit. The local slopes of $\rkick$ between neighboring points drift from $0.98$ to $0.85$ to $0.73$ at $N=24$, and the box size in physical units, $Nag$, shrinks from $16.8$ to $6.0$ across the scan. A controlled continuum statement would keep the physical volume fixed, check boundary effects, and include the additive mass shift of the staggered lattice Schwinger model, $m_{\rm lat}=m-g^2a/8$~\cite{Dempsey2022}, with which the renormalized ratio $m/g$ varies between $0.53$ and $0.59$ across our scan at fixed bare $m/g=0.5$. What the scan does show is that the kick removes the volume factor but not the decrease of the overlap $\Zeff$ with $a$. That decrease reflects the fact that a lattice-normalized local operator probes an ever smaller physical region; it affects every method that starts from such an operator, and smeared or optimized interpolators~\cite{Turco2025} would address it directly.

\subsection{Moving packets}
\label{sec:res_moving}

\begin{figure*}[t]
  \centering
  \includegraphics[width=\textwidth]{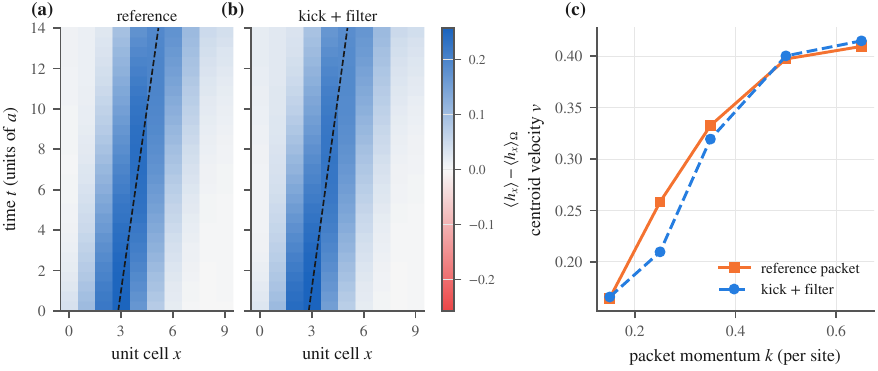}
  \caption{Moving packets ($N=20$, $\sigma=1.5$). (a),(b)~Space-time map of the vacuum-subtracted energy density, Eq.~\eqref{eq:edens}, for $k=0.35$: (a)~reference state built with the linear source and the exact filter; (b)~odd time-split kick plus filter ($F=0.993$). The dashed lines are the energy centroids. (c)~Fitted centroid velocities versus packet momentum.}
  \label{fig:moving}
\end{figure*}

Table~\ref{tab:moving} and Fig.~\ref{fig:moving} summarize moving packets prepared with the odd time-split kick, Eq.~\eqref{eq:split}, for $N=20$, $\sigma=1.5$, $j_c=3$, and $k=0.15$--$0.65$. The fidelity with the reference packet ranges from $0.983$ to $0.999$, and the success probability from $0.14$ to $0.23$. The reference packet is itself filtered: of the weight of $G_k\Om$ on the band levels below $M_2$, the window discards $0.2\%$ at $k=0.15$, $2.0\%$ at $k=0.35$, and $19.5\%$ at $k=0.65$ (Table~\ref{tab:moving}). At the largest momenta the kick therefore reproduces a significantly filtered target, and its high fidelity to that target says little about its fidelity to an unfiltered moving packet. We evolve both states with $H$ up to $t=14$ and track the vacuum-subtracted energy density
\begin{equation}
  \varepsilon_j(t)=\braket{h_j}_t-\braket{h_j}_\Omega,
  \label{eq:edens}
\end{equation}
where $h_j$ collects the mass, hopping and electric terms of cell $j$. The centroid of $\varepsilon_j$ is fitted linearly over the sampled times $t=1,1.5,\ldots,8$. The fitted centroid velocities of the kick-and-filter packets agree with those of the reference packets to within $0.7$--$4\%$, except at $k=0.25$ ($0.210$ versus $0.258$, a $19\%$ deviation), where the fidelity is also lowest. Neither fit is an exact group velocity: the derivative of the band fit $E(q)$, converted to sites per unit time with $q=2k$, gives for instance $0.418$ at $k=0.35$, compared with fitted centroid velocities of $0.333$ (reference) and $0.319$ (kick). Broad packets on a short open chain are not expected to move at the band group velocity of their central momentum, and we use the reference packet as the benchmark. The energy-density profiles agree with a cosine similarity of at least $0.993$ at all sampled times.

The time-split kick depends on two inputs that an implementation must fix: the energy $E_k$, which has to be estimated, and the phase origin $x_0$. For $N=16$ and $k=0.35$, with the angle reoptimized in every case, scaling the energy $E_k$ in $\tau=\pi/2E_k$ by factors between $0.8$ and $1.2$ keeps the fidelity between $0.993$ and $0.995$, while the success probability varies between $0.146$ and $0.193$. Moving the phase origin $x_0$ from $0$ to the packet center or to $x_0=1$ changes the fidelity from $0.993$ to $0.9985$ and $0.988$, and the success probability from $0.191$ to $0.154$ and $0.210$, that is, by $-20\%$ and $+10\%$. The finite-angle output thus depends on the phase convention, as expected from the remarks after Eq.~\eqref{eq:Dk}; the fidelity changes only at the percent level, but the success probability changes appreciably.

\begin{table}[b]
\caption{Moving packets ($N=20$, $\sigma=1.5$, odd time-split kick). $E_k$ is the reference packet energy above the vacuum, and ``loss'' is the fraction of the band weight of $G_k\Om$ (levels below $M_2$) removed by the window, $1-\|FP_1G_k\Om\|^2/\|P_1G_k\Om\|^2$. The velocities are fitted centroid velocities in sites per unit time; ``cos'' is the minimal cosine similarity of the energy-density profiles over $0\le t\le14$.}
\label{tab:moving}
\begin{ruledtabular}
\setlength{\tabcolsep}{2.5pt}
\begin{tabular}{cccccccc}
\multicolumn{1}{c}{$k$} & \multicolumn{1}{c}{$E_k$} & \multicolumn{1}{c}{loss} & \multicolumn{1}{c}{$\rkick$} & \multicolumn{1}{c}{$F$} & \multicolumn{1}{c}{$v_{\rm ref}$} & \multicolumn{1}{c}{$v_{\rm kick}$} & \multicolumn{1}{c}{cos}\\
\colrule
0.15 & 0.839 & 0.002 & 0.169 & 0.997 & 0.165 & 0.166 & 0.999\\
0.25 & 0.859 & 0.006 & 0.233 & 0.983 & 0.258 & 0.210 & 0.994\\
0.35 & 0.886 & 0.020 & 0.190 & 0.993 & 0.333 & 0.319 & 0.998\\
0.50 & 0.929 & 0.078 & 0.161 & 0.999 & 0.397 & 0.400 & 1.000\\
0.65 & 0.967 & 0.195 & 0.144 & 0.992 & 0.409 & 0.415 & 0.998\\
\end{tabular}
\end{ruledtabular}
\end{table}

\subsection{Two packets and their evolution}
\label{sec:res_two}

\begin{figure*}[t]
  \centering
  \includegraphics[width=\textwidth]{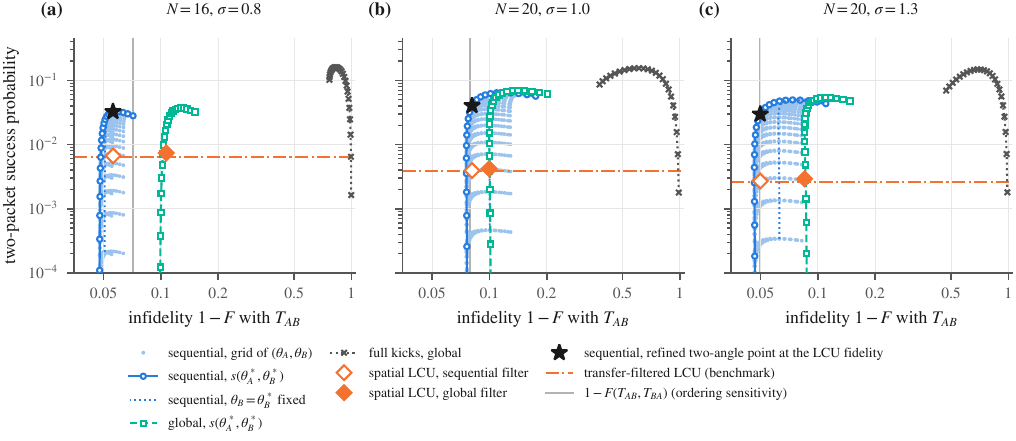}
  \caption{Two packets moving toward each other ($k=\pm0.35$, odd time-split kicks): success probability versus infidelity with the reference $T_{AB}$, Eq.~\eqref{eq:Tref}, for (a)~$N=16$, $\sigma=0.8$, (b)~$N=20$, $\sigma=1.0$, and (c)~$N=20$, $\sigma=1.3$. Lines connect scans in the order of increasing angle, $s=0.05,0.10,\ldots,1.2$, along the common scale $(\theta_A,\theta_B)=s(\theta_A^*,\theta_B^*)$: sequential protocol (blue circles), global protocol (green squares), and full-kick control (gray crosses). The dotted blue line varies only $\theta_A$ with $\theta_B=\theta_B^*$ fixed. Light blue dots are the sequential protocol on the grid of independent scales $(s_A,s_B)$. Orange diamonds are spatial LCUs with the same filters as the kick protocols (open: sequential; filled: global); the star marks the refined two-angle sequential point with at least the fidelity of its matched LCU (Table~\ref{tab:fixedF}). The dash-dotted line is the benchmark $\rtr$, the success probability of the transfer-filtered reference with unit time one-norm, which has $1-F=0$. The vertical gray line marks $1-F(T_{AB},T_{BA})$, a measure of the sensitivity of the reference to operator ordering. The probability axis is cut at $10^{-4}$, which hides $22$, $10$, and $14$ of the $576$ grid points in (a)--(c) and the ray points at $s=0.05$ and $0.10$.}
  \label{fig:two}
\end{figure*}

\begin{figure}[t]
  \centering
  \includegraphics[width=\columnwidth]{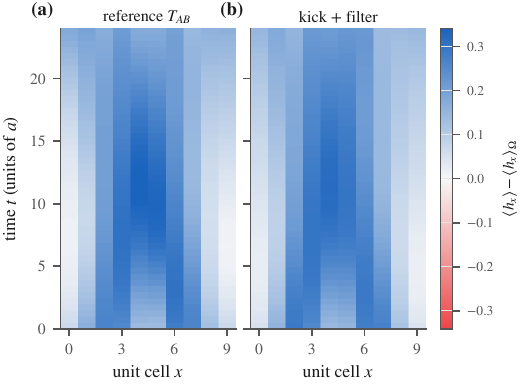}
  \caption{Evolution of two filtered packets ($N=20$, $\sigma=1.3$, $k=\pm0.35$): vacuum-subtracted energy density of (a)~the reference two-packet state $T_{AB}$ and (b)~the kick-and-filter state (global protocol at its $x_0=0$ common-scale probability optimum, fidelity $0.89$), evolved exactly in the computed eigenbasis. The profiles agree with a cosine similarity of at least $0.991$, and their largest relative Euclidean deviation is approximately $13.3\%$.}
  \label{fig:collision}
\end{figure}

\begin{figure*}[t]
  \centering
  \includegraphics[width=\textwidth]{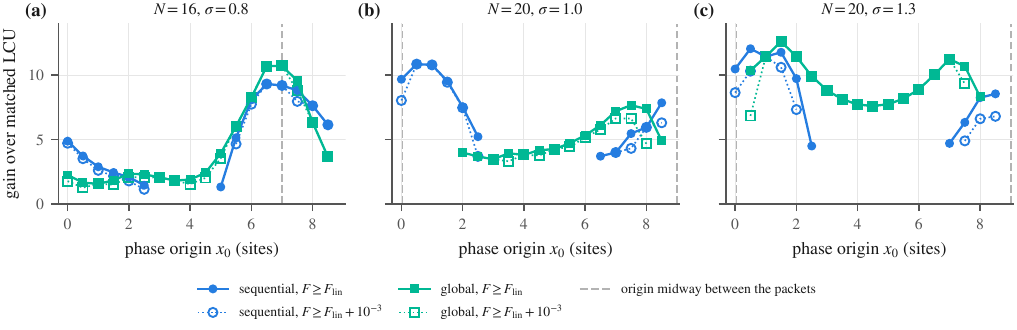}
  \caption{Dependence of the two-packet comparison on the common phase origin $x_0$ of the smearing functions, over one period $\pi/k$, for (a)~$N=16$, $\sigma=0.8$, (b)~$N=20$, $\sigma=1.0$, and (c)~$N=20$, $\sigma=1.3$. For each sampled $x_0$ (step $0.5$), the curves give the largest gain over the matched linear control among the common-scale angles $s(\theta_A^*,\theta_B^*)$, $s=0.50,0.55,\ldots,1.0$ ($1.5$ in (a)), whose fidelity with $T_{AB}$ reaches that of the control (filled symbols, solid lines) or exceeds it by at least $10^{-3}$ (open symbols, dotted lines). Here $\theta_J^*$ are the $x_0=0$ single-packet optima. Gaps mean that no sampled scale qualifies. The reference and the controls do not depend on $x_0$. Dashed lines mark the origin midway between the packet centers, for which $g_A$ and $g_B$ are mirror images of each other. Table~\ref{tab:phase} reports selected points from this scan.}
  \label{fig:phase}
\end{figure*}

We prepare two packets with $k_A=+0.35$ and $k_B=-0.35$, centered at cells $j_A=2.5$ and $j_B=6.5$ for $N=20$ ($1.5$ and $5.5$ for $N=16$), and compare with the reference $T_{AB}$ of Eq.~\eqref{eq:Tref}. The results are collected in Tables~\ref{tab:two}--\ref{tab:phase} and Figs.~\ref{fig:two}--\ref{fig:phase}.

We first characterize the reference. Exchanging the order of the two creation operators changes it appreciably: the fidelity between $T_{AB}$ and $T_{BA}$ is $0.929$ at $N=16$ and $0.921$ ($\sigma=1.0$) and $0.951$ ($\sigma=1.3$) at $N=20$. Particle--hole conjugation combined with reflection maps $G_A$ onto $G_B$ for our mirror-symmetric centers, up to phases, and applying it to $T_{AB}$ gives the same numbers; this is a consistency check of the same comparison, not an independent test. The infidelities $0.071$, $0.079$, and $0.050$ measure the sensitivity of the finite-volume construction to the operator ordering. They are not an uncertainty interval for a physical scattering state, and we use the ordered $T_{AB}$ throughout as a precisely defined reference. Narrower energy distributions and larger separations should reduce the ordering dependence.

About $13\%$ of the weight of $T_{AB}$ ($13.1\%$, $12.7\%$, and $12.8\%$) lies below the nominal threshold $2M$, most of it on a single level: $11.0\%$ on a level at $1.610=2M-0.021$ at $N=16$, and $11.3\%$ and $11.4\%$ on a level at $2M-0.019$ at $N=20$. Among the levels below $2M$, this level has the largest overlap with the normalized product of two separated static sources ($1.5\%$ at $N=16$). It also carries $17\%$ of the weight of a centered single $\Ocal_1$ source and $8.5\%$ of a single $\Ocal_3$ source. We therefore describe it only as a candidate level with appreciable two-source overlap. Our observables do not determine its particle content: overlaps are not probabilities of a particle number, the combined symmetry allows mixing, and twice a finite-box excitation energy is only a comparator. A stronger assignment would require a basis of single and pair operators and a study of the levels as a function of the volume.

The fidelities also depend on the lower window edge, which we move from $M/2$ to $M-4w$ one place at a time at $N=16$, with the angles fixed. Moving it in the two filters of the reference alone changes the reference by $3.4\%$ in fidelity but the fidelities of the sequential and global linear controls only from $0.944$ to $0.936$ and from $0.893$ to $0.893$. Moving it in the total-energy window of the protocols alone lowers them to $0.885$ and $0.827$, because the shifted edge, at $E_B+M-4w=1.619$, strongly suppresses the level at $1.610$: the filter amplitude there drops from one to $0.266$, so that $7.1\%$ of the weight on that level is transmitted; moving both lowers them to $0.907$ and $0.852$, and the kick protocols follow. Conversely, tuning the edges of the total-energy window on the reference raises the two control fidelities to $0.964$ and $0.947$. The fidelities of $0.92$--$0.95$ reported below are therefore not a universal ceiling; they refer to one reasonable window that has not been tuned.

The success probabilities are shown against the fidelity in Fig.~\ref{fig:two}; all scans are drawn in the order of increasing angle. The relevant LCU comparison uses the same filtering protocol: the linear controls of Sec.~\ref{sec:twopk} are spatial LCUs with matched filters. At the angles that maximize the success probability (Table~\ref{tab:two}), the global kick protocol succeeds $5.0$, $16.5$, and $18.4$ times more often than the global linear control, and the sequential protocol $4.9$, $16.4$, and $18.4$ times more often than the sequential linear control. Relative to the transfer-filtered benchmark $\rtr$, the global gains are $5.8$, $17.7$, and $20.4$. These numbers compare states of different fidelity: at the optimum the kick states are less faithful than the controls, by up to $4$ percentage points.

The weak-angle limits of Eq.~\eqref{eq:limits}, extrapolated from scale factors $0.005$--$0.02$, are listed in Table~\ref{tab:limits}. The sequential limit with both angles taken to zero is more faithful than the sequential control in all three configurations. The global limit is more faithful than the global control at $N=16$ but falls short of it at $N=20$, by $0.0018$ and $0.0024$; along the ray the global fidelity first rises, to $0.90015$ and $0.91478$ at $s\simeq0.45$--$0.5$, within $10^{-4}$ of the controls but below them. Holding $\theta_B$ at its single-packet optimum and taking only $\theta_A\to0$ gives a less faithful limit at $N=20$ ($0.900$ and $0.937$), because the single moving packet $B$ then has fidelity $0.971$ or $0.982$. At the probability optimum, the kick protocols lose between $1.1$ and $4.2$ percentage points in fidelity relative to their joint weak-angle limits, and the sequential protocol is the more faithful of the two, by $2$--$7$ points, at a $7$--$12\%$ lower success probability.

Table~\ref{tab:fixedF} compares the protocols at fixed fidelity. Its angles are given to six decimals because the margins are small: rounded to three decimals, two of the global angle pairs would miss their thresholds by as much as $8.2\times10^{-6}$. At the fidelity of its matched control, the sequential protocol succeeds $4.89$, $10.25$, and $11.03$ times more often than that control; the best points found lie close to the common-scale ray, which gives $4.9$, $10.2$, and $11.0$. The margins over the threshold are small by construction, $4.0\times10^{-5}$, $3.0\times10^{-5}$, and $2.1\times10^{-5}$, and they depend on calibration. Shifting the center of $F_2$ by $\pm0.001$ for both the kick protocol and its control changes the margin at $N=20$, $\sigma=1.3$ to $+6.2\times10^{-5}$ and $-2.7\times10^{-5}$. Changing only the shift in $F_2$ for the kick, using the prepared first-stage mean energy and retaining the original delays and linear control, would move the shift from $0.8849$ to $0.8910$ at $N=16$ and leave the fidelity $0.0013$ below the threshold; the convention of Eq.~\eqref{eq:EB} is therefore part of the protocol. On the common-scale ray at $s=0.65$ the margins at $N=20$ are $7\times10^{-4}$ and $4\times10^{-4}$, with gains of $9.7$ and $10.5$, and they stay above $3.3\times10^{-4}$ under the same $\pm0.001$ shifts. Such points are the more useful operating points when the filters are calibrated imperfectly. Relaxing the threshold by $0.01$, the sequential gains become $4.9$, $14.3$, and $17.0$.

In the common-scale scan with $x_0=0$, the global protocol reaches the fidelity of its control only at $N=16$, with a gain of $2.5$, and it succeeds $4.6$, $13.4$, and $16.9$ times more often at a fidelity $0.01$ below it. Forcing both angles to move together is restrictive, however. With independent scales at $N=20$ and $\sigma=1.0$, the angles $(\theta_A,\theta_B)=(0.522379,0.691303)$, that is, $(s_A,s_B)=(0.38,0.50)$, give $\rho=0.013579$ at $F=0.900269$, above the control fidelity $0.900199$, a gain of $3.23$. On a grid $(s_A,s_B)\in[0.10,0.80]^2$ with step $0.05$, six points qualify, and refinement gives $(\theta_A,\theta_B)=(0.584240,0.691303)$ with a gain of $3.89$ and a margin of $2.1\times10^{-5}$. At $\sigma=1.3$ no point on the same grid qualifies; the largest global fidelity there is $0.914777$, $7\times10^{-5}$ below the control. These values are attained at the stated angles and are not optima; where no qualifying point is reported, the statement refers only to the sampled scans.

The phase origin is a further free parameter of the kicks (Sec.~\ref{sec:split}); the preceding two-packet scans use $x_0=0$. Moving it leaves $T_{AB}$ and the controls unchanged to $1.5\times10^{-15}$ in relative norm, and $x_0=\pi/k$ reproduces $x_0=0$ to $10^{-15}$. Figure~\ref{fig:phase} scans one period, using the common-scale angles built from the $x_0=0$ single-packet optima. The comparison depends strongly on the origin: for $4$, $7$, and $8$ of the $18$ sampled origins the sequential protocol does not reach its control anywhere on the sampled ray. Table~\ref{tab:phase} lists, for each configuration and protocol, the sampled point with the largest gain among those whose fidelity exceeds that of the control by at least $10^{-3}$. At $N=20$ the sequential gains, $10.9$ and $11.5$, are close to those of Table~\ref{tab:fixedF}, but the margins are $38$ and $50$ times larger; at $\sigma=1.0$ the origin $x_0=1$ gives a gain of $10.8$ with a margin of $2.0\times10^{-3}$. At $N=16$ the sequential gain rises from $4.9$ to $9.3$. The global protocol, which in the common-scale scan with $x_0=0$ reaches its control only at $N=16$, now does so in all three configurations, with gains of $10.7$, $6.6$, and $12.6$; at $N=20$ and $\sigma=1.3$, $(x_0,s)=(3.5,0.75)$ gives a global fidelity $0.0150$ above the control at a gain of $8.02$.

We applied to these points the tests described above for Table~\ref{tab:fixedF}. All six keep margins above $10^{-3}$ when the center of $F_2$ is shifted by $\pm0.001$ for the kick and its control together, and the three sequential points remain above threshold when only the shift in $F_2$ for the kick is set to the prepared first-stage mean energy, with margins of $4.2$, $2.5$, and $1.6\times10^{-3}$. Evaluating the six points with the scaled Taylor action instead of the Chebyshev evolution changes their probabilities and fidelities by less than $2\times10^{-13}$. Their maximal profile deviations are $9.5\%$, $11.3\%$, and $7.7\%$ (sequential) and $13.3\%$, $9.2\%$, and $9.1\%$ (global), against $7.0\%$, $11.6\%$, $7.1\%$, $14.7\%$, $9.4\%$, and $8.7\%$ for the corresponding controls. At $N=16$ the best origins lie near the midpoint between the packet centers, where $g_A$ and $g_B$ are mirror images of each other. At $N=20$ this midpoint is equivalent to $x_0\simeq0.02$, and the best origins lie $0.5$ to $2$ sites away from it, so symmetry alone does not predict the best origin. We have not varied the two phases independently or combined the phase scan with independent angle scales. The entries of Table~\ref{tab:phase} are attained values, not optima.

Two controls clarify what the fidelities mean. First, the full-kick control applies the time-split kicks $K_A(\theta_A)K_B(\theta_B)$ of Eq.~\eqref{eq:split} at $x_0=0$, without odd-branch selection, followed by the global filter. It reaches at most $F=0.23$, $0.62$, and $0.53$ over the $24$ sampled scales $s=0.05$--$1.2$; the even powers of the source are thus harmful in this setting. Second, an exact energy-transfer filter on the second operation would remove only the mean-energy approximation of the shifted filter. The global protocol would still omit the first filter, and finite kicks would still differ from the linear sources. Applying GQSP to the superoperator $[H,\,\cdot\,]$ would, in addition, require a circuit that applies the resulting operator to a state of known normalization; the time-sampled LCU, whose success probability is $\rtr$ for unit time one-norm, is one such implementation.

Finally, we evolve the two-packet states prepared with the global protocol at its $x_0=0$ common-scale probability optimum up to $t=24$; see Fig.~\ref{fig:collision}. The evolution is exact in the computed eigenbasis. The packets approach, overlap around $t\approx10$--$12$, and separate again. The energy-density profiles of the kick-and-filter and reference states agree with a cosine similarity of at least $0.991$ at the sampled times ($0.987$ for $N=16$, rounded), but the cosine discards the overall scale. For the plotted case, $N=20$ and $\sigma=1.3$, the maximal relative Euclidean deviation, $\max_t\|\varepsilon_{\rm kick}-\varepsilon_{\rm ref}\|_2/\|\varepsilon_{\rm ref}\|_2$ over the $49$ sampled times, is approximately $13.3\%$, and the pure-state trace distance is $0.33$. For $\sigma=1.0$ these are $13.8\%$ and $0.375$, with minimum cosine $0.992$; for $N=16$ they are $16.3\%$ and $0.357$. The sequential states of Table~\ref{tab:fixedF} at the control fidelity reproduce the profiles with maximal deviations of $9.1\%$, $11.3\%$, and $7.5\%$, close to those of their sequential linear controls, $7.0\%$, $11.6\%$, and $7.1\%$; at $N=20$ the fixed-fidelity gains thus come with profile errors comparable to those of the controls. The energy density shows the packets approaching, overlapping, and separating; identifying the species, a phase shift, or the outgoing particle content would require further observables and the higher fidelities discussed above.

\begin{table*}[t]
\footnotesize
\caption{Two packets ($k=\pm0.35$). $F_{AB|BA}$ is the fidelity between the references $T_{AB}$ and $T_{BA}$. $\rtr$ is the success probability of the transfer-filtered reference with $C=1$ and unit time one-norm. The linear controls are spatial LCUs with the same filters as the kick protocols. All fidelities refer to $T_{AB}$. Here $x_0=0$. The kick entries are at the angles that maximize the success probability (sequential: $\theta_B=\theta_B^*$, $\theta_A$ optimized; global: common scale optimized), so they compare states of different fidelity; Table~\ref{tab:fixedF} compares at fixed fidelity. The gains compare each kick protocol with the linear control that uses the same filter; ``full-kick $F$'' is the largest fidelity of the full-kick control over the $24$ sampled scales $s=0.05$--$1.2$.}
\label{tab:two}
\begin{ruledtabular}
\begin{tabular}{cccccccccc}
$N$ & $\sigma$ & $F_{AB|BA}$ & $\rtr$ & linear seq.\ $\rho$ / $F$ & linear global $\rho$ / $F$ & kick seq.\ $\rho$ / $F$ & kick global $\rho$ / $F$ & gain seq./global & full-kick $F$\\
\colrule
16 & 0.8 & 0.929 & 0.00639 & 0.00666 / 0.944 & 0.00740 / 0.893 & 0.0329 / 0.942 & 0.0372 / 0.873 & 4.9 / 5.0 & 0.23\\
20 & 1.0 & 0.921 & 0.00392 & 0.00393 / 0.919 & 0.00420 / 0.900 & 0.0645 / 0.882 & 0.0693 / 0.859 & 16.4 / 16.5 & 0.62\\
20 & 1.3 & 0.951 & 0.00264 & 0.00270 / 0.950 & 0.00292 / 0.915 & 0.0495 / 0.926 & 0.0538 / 0.890 & 18.4 / 18.4 & 0.53\\
\end{tabular}
\end{ruledtabular}
\end{table*}

\begin{table}[t]
\caption{Weak-angle limits of the two-packet kick protocols, Eq.~\eqref{eq:limits}: fidelities with $T_{AB}$ of the normalized outputs as the indicated angles tend to zero, obtained by Richardson extrapolation (the extrapolations on successive pairs of scales agree to better than $2\times10^{-9}$). ``Seq., both'' takes both angles to zero; ``seq., fixed $B$'' keeps $\theta_B=\theta_B^*$. The last two columns are the linear controls of Table~\ref{tab:two}.}
\label{tab:limits}
\begin{ruledtabular}
\setlength{\tabcolsep}{1.5pt}
\begin{tabular}{ccccccc}
$N$ & $\sigma$ & global & seq., both & seq., fixed $B$ & lin.\ global & lin.\ seq.\\
\colrule
16 & 0.8 & 0.9011 & 0.9523 & 0.9493 & 0.8933 & 0.9439\\
20 & 1.0 & 0.8984 & 0.9236 & 0.8996 & 0.9002 & 0.9189\\
20 & 1.3 & 0.9124 & 0.9532 & 0.9372 & 0.9148 & 0.9501\\
\end{tabular}
\end{ruledtabular}
\end{table}

\begin{table*}[t]
\footnotesize
\setlength{\tabcolsep}{3.2pt}
\caption{Two-packet preparation at a minimum fidelity. Each protocol is compared with its own matched linear control, of fidelity $F_{\rm lin}$ with the ordered reference $T_{AB}$ (Table~\ref{tab:two}); with the relaxation $\Delta$ the threshold is $F_{\rm lin}-\Delta$. The success probability $\rho$, the fidelity $F$, and the gain over the matched control are evaluated directly at the displayed angles (in radians), and every entry satisfies its threshold at these angles. We compare against the unrounded control fidelities. In configuration order the sequential and global control pairs are approximately $(0.94393249,0.89334419)$, $(0.91888752,0.90019929)$ and $(0.95014083,0.91484762)$. The energies $E_A$ and $E_B$ are fixed by Eq.~\eqref{eq:EB}. Sequential points come from the search over independent scales $(s_A,s_B)$; global points follow the common-scale ray up to rounding. They are attained values, not optima. A dash means that no qualifying point was found on the sampled common-scale ray; Sec.~\ref{sec:res_two} gives global points with independent scales. All entries use the phase origin $x_0=0$; Table~\ref{tab:phase} gives other origins.}
\label{tab:fixedF}
\begin{ruledtabular}
\begin{tabular}{ccc cccc cccc}
 & & & \multicolumn{4}{c}{sequential} & \multicolumn{4}{c}{global}\\
$N$ & $\sigma$ & $\Delta$ & $(\theta_A,\theta_B)$ & $\rho$ & $F$ & gain & $(\theta_A,\theta_B)$ & $\rho$ & $F$ & gain\\
\colrule
16 & 0.8 & 0 & (1.231138, 1.097586) & 0.032560 & 0.943972 & 4.89 & (0.818845, 0.714888) & 0.018750 & 0.893347 & 2.53\\
16 & 0.8 & 0.01 & (1.315819, 1.131707) & 0.032906 & 0.941803 & 4.94 & (1.121858, 0.979432) & 0.033931 & 0.883350 & 4.59\\
20 & 1.0 & 0 & (0.931347, 0.909063) & 0.040332 & 0.918917 & 10.25 & --- & --- & --- & ---\\
20 & 1.0 & 0.01 & (1.120365, 1.119910) & 0.056344 & 0.908914 & 14.33 & (1.058671, 1.064773) & 0.056428 & 0.890207 & 13.43\\
20 & 1.3 & 0 & (0.730104, 0.699465) & 0.029735 & 0.950162 & 11.03 & --- & --- & --- & ---\\
20 & 1.3 & 0.01 & (0.934104, 0.922755) & 0.045795 & 0.940167 & 16.98 & (0.922425, 0.924501) & 0.049512 & 0.904855 & 16.94\\
\end{tabular}
\end{ruledtabular}
\end{table*}

\begin{table*}[t]
\footnotesize
\setlength{\tabcolsep}{3.0pt}
\caption{Two-packet preparation with a shifted phase origin $x_0$. For each configuration and protocol, the entry is the point of Fig.~\ref{fig:phase} with the largest gain among those whose fidelity $F$ with $T_{AB}$ exceeds the fidelity $F_{\rm lin}$ of the matched linear control by at least $10^{-3}$. The angles are $(\theta_A,\theta_B)=s(\theta_A^*,\theta_B^*)$, rounded to six decimals, and the probability, fidelity, and gain are evaluated directly at these angles. The reference, the controls, and the energies $E_A$ and $E_B$ are those of Tables~\ref{tab:two} and~\ref{tab:fixedF}. ``Margin'' is $F-F_{\rm lin}$; ``shifted'' is the smaller margin when the center of $F_2$ moves by $\pm0.001$ for the kick protocol and its control together. The last column gives the largest gain of the same scan at $x_0=0$ with $F\geq F_{\rm lin}$; a dash means that none qualifies. The entries are attained values on a sampled grid, not optima.}
\label{tab:phase}
\begin{ruledtabular}
\begin{tabular}{ccccccccccccc}
$N$ & $\sigma$ & protocol & $x_0$ & $s$ & $(\theta_A,\theta_B)$ & $\rho$ & $F$ & $F_{\rm lin}$ & $10^3\times$margin & $10^3\times$shifted & gain & gain at $x_0=0$\\
\colrule
16 & 0.8 & sequential & 6.5 & 1.00 & (1.302791, 1.137394) & 0.062116 & 0.945365 & 0.943932 & 1.432 & 1.314 & 9.32 & 4.88\\
 &  & global & 7 & 1.05 & (1.367931, 1.194264) & 0.079487 & 0.896209 & 0.893344 & 2.865 & 2.576 & 10.75 & 2.25\\
20 & 1.0 & sequential & 0.5 & 0.70 & (0.962277, 0.967824) & 0.042743 & 0.920009 & 0.918888 & 1.122 & 1.075 & 10.87 & 9.69\\
 &  & global & 7 & 0.65 & (0.893543, 0.898693) & 0.027934 & 0.901906 & 0.900199 & 1.707 & 1.676 & 6.65 & ---\\
20 & 1.3 & sequential & 1 & 0.70 & (0.751578, 0.753270) & 0.030892 & 0.951216 & 0.950141 & 1.075 & 1.003 & 11.45 & 10.49\\
 &  & global & 1.5 & 0.80 & (0.858946, 0.860880) & 0.036889 & 0.916141 & 0.914848 & 1.293 & 1.165 & 12.62 & ---\\
\end{tabular}
\end{ruledtabular}
\end{table*}

\subsection{Gate-level circuit and the cost of the filter}
\label{sec:filtercost}

To verify the method at the gate level, we implemented Fig.~\ref{fig:circuit} in PennyLane~\cite{PennyLane} (version 0.42) for $N=10$ system qubits plus the two ancillas. The vacuum is loaded exactly with a state-preparation routine; as in Ref.~\cite{Turco2025}, vacuum preparation is treated as a separate problem~\cite{Farrell2024vac,Poulin2009,Ge2019,LinTong2020}. The kick uses $\sigma=1$ and $\theta=0.8863$. Each factor is a pair of commuting three-qubit Pauli rotations, $e^{i\phi\,YXZ/2}$ and $e^{-i\phi\,XYZ/2}$ with $\phi=\theta g(x)$, on the cell and ancilla $b$. The unitary $U_c$ is a second-order product formula~\cite{Suzuki1991,Childs2021Trotter} with $r$ steps per call, and the GQSP phases are computed with PennyLane's \texttt{poly\_to\_angles}. We choose $\tau=2\pi/(\Delta+2)=0.663$, where $\Delta$ is the spectral width of the zero-charge sector, so that the whole sector fits into one period. The circuit window has a wider edge, $w=0.04$, and correspondingly $\lambda_{\rm hi}=M_2-3w$; its exact reference therefore differs slightly from that of the numerics window. The Pauli Hamiltonian agrees with the sparse one to machine precision. The weight of the selected branch outside the zero-charge sector, summed directly over the out-of-sector amplitudes, is below $10^{-31}$.

\begin{figure*}[t]
  \centering
  \includegraphics[width=\textwidth]{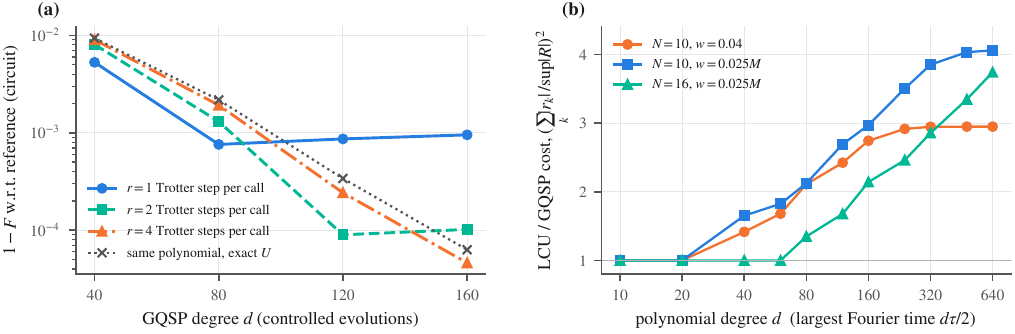}
  \caption{Gate-level implementation and filter normalization. (a)~Infidelity of the PennyLane circuit output (postselected on $a=0$, $b=1$) with respect to the reference state, versus GQSP degree $d$, for $r=1,2,4$ second-order Trotter steps per controlled evolution ($N=10$, $\sigma=1$). The dotted gray curve applies the same polynomial with the exact evolution. (b)~Factor $(\sum_k|r_k|/\sup|R|)^2$ by which an LCU over time samples succeeds less often than GQSP when both implement the same truncated Fourier series $R$ of the window, versus the polynomial degree, for two windows and two lattice sizes. The coefficients are the unscaled Fourier coefficients of $F$ (Sec.~\ref{sec:filtercost}).}
  \label{fig:circuitres}
\end{figure*}

Table~\ref{tab:circuit} and Fig.~\ref{fig:circuitres}(a) show the results. The exact matrix-function state has success probability $0.131$ and fidelity $0.99999$ with the reference, compared with $\rsp=0.070$. The circuit reaches success probabilities of $0.11$--$0.13$. Already at $d=40$ and $r=1$, about $7.9\times10^3$ gates after PennyLane's device-level decomposition, the infidelity is $5\times10^{-3}$, and it falls to $4.6\times10^{-5}$ at $d=160$ and $r=4$. To separate the two sources of error we applied the same finite Fourier series with the exact evolution: its infidelity falls monotonically, from $9.4\times10^{-3}$ at $d=40$ to $6.3\times10^{-5}$ at $d=160$. The plateau near $10^{-3}$ for $r=1$ is therefore product-formula error; at low degree the two errors partially cancel. These gate counts include composite gates and exclude vacuum preparation and qubit routing; they demonstrate correctness, not an optimized resource estimate.

Figure~\ref{fig:circuitres}(b) compares the two ways of realizing the same truncated Fourier series $R$ of the window. GQSP can implement $R/\sup|R|$, whereas an LCU over time samples implements $R/\sum_k|r_k|$, so the success probability of the latter is lower by the factor $(\sum_k|r_k|/\sup|R|)^2\ge1$. This factor is one at low degree, where $\sup|R|=\sum_k|r_k|$, $1.4$ at $d=40$ for the circuit window, and approaches $2.95$ for the circuit window and $4.06$ for the sharper numerics window at $N=10$ once the series has converged; at $N=16$ the sharper series has not converged at the largest degree shown. The panel uses the unscaled Fourier coefficients of $F$ itself on an $8192$-point grid, which differ slightly from the scaled circuit coefficients of Appendix~\ref{app:gqsp}. The factor depends on the window and on the degree, so we do not fold it into the gains quoted above. For two packets with different smearings, each filter must be accounted for separately.

\begin{table}[b]
\caption{PennyLane circuit, $N=10$ plus two ancillas. $d$ is the GQSP degree, $r$ the number of Trotter steps per call, and $t_{\rm tot}=3d\tau/2$ the total simulated evolution time, of which $d\tau$ is controlled. ``Exact $U$'' applies the same polynomial with the exact evolution. ``Gates'' counts operations after PennyLane's device-level decomposition. Here $F$ is the fidelity with the filtered linear reference. Exact matrix-function success probability: $0.131$.}
\label{tab:circuit}
\begin{ruledtabular}
\begin{tabular}{ccdcccr}
$d$ & $r$ & \multicolumn{1}{c}{$t_{\rm tot}$} & success & $1-F$ & $1-F$ (exact $U$) & gates\\
\colrule
40  & 1 & 39.8  & 0.121 & $5.3\times10^{-3}$ & $9.4\times10^{-3}$ & 7\,899\\
80  & 1 & 79.6  & 0.110 & $7.6\times10^{-4}$ & $2.2\times10^{-3}$ & 15\,779\\
120 & 2 & 119.4 & 0.123 & $9.0\times10^{-5}$ & $3.4\times10^{-4}$ & 46\,339\\
160 & 2 & 159.2 & 0.127 & $1.0\times10^{-4}$ & $6.3\times10^{-5}$ & 61\,779\\
160 & 4 & 159.2 & 0.127 & $4.6\times10^{-5}$ & $6.3\times10^{-5}$ & 122\,259\\
\end{tabular}
\end{ruledtabular}
\end{table}

\subsection{Robustness}
\label{sec:robust}

\begin{figure*}[t]
  \centering
  \includegraphics[width=\textwidth]{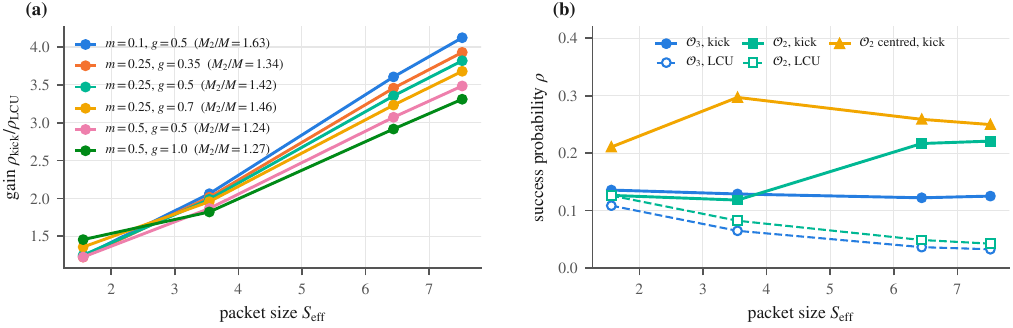}
  \caption{Robustness ($N=16$, $k=0$). (a)~Gain $\rkick/\rsp$ versus packet size for six choices of $(m,g)$, with $\Ocal_3$. (b)~Success probabilities of kick plus filter (solid) and spatial LCU (dashed) for the interpolators $\Ocal_3$ and $\Ocal_2$ at $(m,g)=(0.25,0.5)$, and for the centered $\Ocal_2$ generator (yellow triangles).}
  \label{fig:robust}
\end{figure*}

Figure~\ref{fig:robust}(a) shows the gain at $N=16$ for six coupling choices, from $(m,g)=(0.1,0.5)$ to $(0.5,1.0)$, which span $M_2/M=1.24$--$1.63$. The curves are nearly universal and reach $3.3$--$4.1$ at $\Seff=7.5$, with fidelities above $0.999$ for $\sigma\ge2$. Panel~(b) compares interpolators. With the uncentered generator, $\Ocal_2$ gives success probabilities of $0.12$--$0.22$ and fidelities of $0.990$--$0.998$. Its vacuum expectation value is large, $\braket{\Omega|G|\Omega}=-2.8$ at $\sigma=2$, and centering the generator, $G\to G-\braket{\Omega|G|\Omega}$, changes the odd branch, because the two signs of the kick acquire opposite phases. The centered $\Ocal_2$ generator, which is the setting of the Poisson model, does better: success probabilities $0.21$--$0.30$, gains of $3.6$--$5.9$ for $\sigma\ge1$, and fidelities above $0.997$. The interpolator $\Ocal_1$ couples weakly to the lightest meson, and both methods give success probabilities of order $10^{-3}$, with fidelities down to $0.914$. No method can compensate for a small overlap, but the kick does not make it worse.

The window must be placed using estimates of $E_0$ and $M_2$. For $N=16$ and $\sigma=2$, shifting the window by up to $\pm0.02$ (2.5\% of $M$), as would follow from an error in $E_0$, or moving its upper edge by the same amount, leaves the fidelity unchanged at $0.9996$; a shift of $+0.05$ brings the upper edge close to the heavier species and raises the infidelity to $1\%$.

\section{Implications for three-dimensional QCD}
\label{sec:qcd}

Equation~\eqref{eq:gain} contains no explicit reference to one spatial dimension. If its assumptions hold, a Gaussian packet of width $\sigma$, in units of the source spacing, has $\Seff\simeq(2\sqrt\pi\sigma)^3$, and the gain per packet is $\Seff/(e\hat\chi)$ with $\hat\chi=\chi_\Ocal/C^2$. Table~\ref{tab:qcd} lists the resulting numbers. They should be read as conditional examples, not predictions, and no source-specific QCD gain follows from our Schwinger-model calculation. The numbers rely on the Poisson estimate of the optimum, which neither proposition fixes, and in addition on four conditions that must be established for the chosen source: (i)~the window isolates the desired one-particle band, (ii)~$\eta$ stays bounded away from zero and $\mu_6$ bounded as the packet grows, as in Propositions~\ref{prop:bound} and~\ref{prop:cumulant}, (iii)~the fidelity at the chosen angle is adequate, and (iv)~the implementation costs of the kick and the filter are acceptable. Squaring the single-packet gains for two packets additionally assumes that the two preparations are independent, which Sec.~\ref{sec:res_two} shows to be only approximately true.

The variance that enters $\eta$ and Eq.~\eqref{eq:gain} can be computed classically. For a centered source with real weights in a translation-invariant bulk,
\begin{equation}
  \langle G^2\rangle=\sum_r \braket{\Omega|\Ocal(0)\Ocal(r)|\Omega}_c\,\sum_x g_x g_{x+r},
  \label{eq:var}
\end{equation}
which reduces to $\|g\|_2^2\chi_\Ocal$ for broad envelopes and summable correlations. For modulated packets the momentum-dependent structure factor replaces $\chi_\Ocal$. Equal-time correlators of this kind are accessible to Euclidean lattice QCD, so the variance of a specified source can be tested classically. One must also specify whether the source is summed over sites or over staggered blocks, since this fixes the meaning of $\sigma$ and $\Seff$.

The factor $C^2/\chi_\Ocal$ requires care. Under a rescaling $\Ocal\to a_0\Ocal$ both $C^2$ and $\chi_\Ocal$ change by $a_0^2$, the optimal angle changes by $1/a_0$, and neither the kick-and-filter state nor the LCU probability changes. A dimensionful normalization such as a factor $1/a$ therefore cannot by itself produce a gain. What remains meaningful is the ratio of the one-norm of a specific unitary decomposition to the vacuum fluctuation of the same operator. A long decomposition with many terms of varying sign can have $C^2\gg\chi_\Ocal$, and then a termwise LCU is disadvantaged relative to the kick. The staggered QCD interpolators of Ref.~\cite{Turco2025} have long unitary decompositions. The inverse success probabilities of about $10^4$ (pions) and $10^8$ (nucleons) quoted there concern the LCU alone and do not determine the gain over it without $\chi_\Ocal$. Whether $\hat\chi\ll1$ holds for those interpolators can be checked classically. Whether a cheaper source with the same filtered overlap exists is a further question, which involves an optimization over sources and a choice of cost model.

\begin{table}[t]
\caption{Conditional estimates of the single-packet gain over a spatial LCU in three spatial dimensions from the Poisson estimate, Eq.~\eqref{eq:gain}, for Gaussian packets of width $\sigma$ (in units of the source spacing), $\Seff=(2\sqrt\pi\sigma)^3$, and two values of $\hat\chi=\chi_\Ocal/C^2$. The last column squares the single-packet gain, which assumes independent preparations. These numbers apply only if the conditions listed in Sec.~\ref{sec:qcd} hold for the chosen mesonic source; they are not QCD simulations.}
\label{tab:qcd}
\begin{ruledtabular}
\begin{tabular}{rrcrr}
$\sigma$ & $\Seff$ & $\hat\chi$ & gain (1 packet) & squared\\
\colrule
2  & 356    & 1.0 & 131 & $1.7\times10^{4}$\\
2  & 356    & 0.3 & 437 & $1.9\times10^{5}$\\
3  & 1\,203 & 1.0 & 442 & $2.0\times10^{5}$\\
5  & 5\,568 & 1.0 & $2.0\times10^{3}$ & $4.2\times10^{6}$\\
10 & 44\,547 & 1.0 & $1.6\times10^{4}$ & $2.7\times10^{8}$\\
10 & 44\,547 & 0.3 & $5.5\times10^{4}$ & $3.0\times10^{9}$\\
\end{tabular}
\end{ruledtabular}
\end{table}

Several further issues limit the scope of these estimates. First, the kick requires a Hermitian generator. For a neutral meson one may use a Hermitian component of a bilinear with nonzero overlap, choosing its phase as necessary. For charged mesons one uses $\Ocal+\Ocal^\dagger$, which creates both charges; when the two charge states are degenerate the energy filter cannot separate them, and a measurement or projection of the conserved charge is needed. Second, baryon sources are odd in the fermion fields. Their contributions at separated points anticommute, the kick no longer factorizes into commuting local gates, and the coherent-state argument of Sec.~\ref{sec:poisson} does not apply. A free fermion mode illustrates the difference: for $G=b+b^\dagger$ with $\{b,b^\dagger\}=1$ one has $G^2=1$, and the success probability is $\sin^2\theta\,\|FG\Om\|^2$ even for a mode delocalized over many cells. A phase such as $e^{i\pi B/2}$ distinguishes $B=+1$ from $B=-1$ but does not by itself project a general state onto $B=+1$, and higher odd powers of the source can populate other baryon-number sectors. Baryons therefore need a separate analysis, and we restrict the present discussion to mesonic sources. Third, the interpolators of Ref.~\cite{Turco2025} are not supported on disjoint cells, so the kick layer no longer factorizes into commuting cell rotations. A product formula is one possible implementation; its depth grows with the number of Pauli strings. Fourth, the window must exclude all lighter states with the same quantum numbers, which in QCD includes multipion states below some resonances; unstable resonances do not provide ordinary isolated one-particle states at all. This last limitation is shared by every Haag--Ruelle construction~\cite{Turco2025}.

\section{Discussion and conclusions}
\label{sec:conclusions}

The LCU implementation of Haag--Ruelle creation operators pays for the spatial smearing term by term, so its cost grows as $\|g\|_1^2$, whereas for a centered source with summable correlations and finite nonzero susceptibility the squared norm of the unfiltered state grows only as $\|g\|_2^2$ in the broad-packet limit. Writing a separable Haag--Ruelle source on the vacuum as a filtered local excitation, Eq.~\eqref{eq:key}, separates creating the excitation from selecting its energy. A unitary kick creates the excitation coherently, and the filter that follows removes much of the distortion of a finite kick, so the angle can be chosen to maximize the success probability. For a static source the success probability at fixed fidelity is bounded from below by a function of $\eta$ and $\mu_6$ alone, and in our data both vary weakly at the largest widths studied. A Poisson model estimates the optimum as $\eta/e$ and gives a gain formula, Eq.~\eqref{eq:gain}, that is accurate to $3$--$13\%$ for the static scan at $N=20$ with packets wider than one cell. In the lattice Schwinger model this yields success probabilities of $0.115$--$0.145$ for stationary packets at fidelities above $0.997$, gains that grow approximately linearly with the packet volume over the tested range, two-packet gains of $10$--$11$ over spatial LCUs with matched filters on $20$ sites at equal or higher fidelity ($16$--$18$ at the probability optimum), and effective lattice-spacing exponents that follow those of the overlap $\Zeff$. The phase origin of the smearing functions, which leaves the target unchanged, is an important additional parameter of the finite kicks: when we choose a common origin for the two packets separately for each protocol and configuration, both two-packet protocols exceed the fidelity of their matched controls by at least $10^{-3}$ in all three configurations, with gains of $6.6$--$12.6$, and the sequential gain on $16$ sites nearly doubles.

The success probability is not the whole cost. For the sequential protocol without amplification, with first-stage probability $p_1$, conditional second-stage probability $p_2$, and stage costs $C_1$ and $C_2$, aborting after a failed first stage gives an expected cost
\begin{equation}
  \frac{C_1+p_1C_2}{p_1p_2},
  \label{eq:cost}
\end{equation}
where $C_1$ includes the preparation of the vacuum. Fixed-point amplitude amplification~\cite{Yoder2014} requires a lower bound on the success probability, which Proposition~\ref{prop:bound} supplies for static sources, and reflections about the prepared input, which require the coherent inverse of the whole preparation, vacuum included. With success probabilities of order $0.1$, a few rounds suffice, while at fixed amplification error the number of rounds for the spatial LCU grows as $\rsp^{-1/2}=C\,(\Seff/\Zeff)^{1/2}$. Amplifying the success flag preserves the conditional state and therefore its fidelity. All gains quoted in this paper are ratios of success probabilities per attempt. An end-to-end speedup would depend in addition on the costs of the two state-preparation circuits, of the vacuum preparation, and of reaching a common filter accuracy.

Our study has clear limitations:
\begin{enumerate}
\item All simulations use $1+1$ dimensions, the Schwinger model, open chains of at most $24$ sites, and a numerically prepared vacuum treated as exact; Ref.~\cite{Turco2025} likewise assumes that the vacuum can be prepared efficiently. The largest packets are truncated by the box.
\item The reference states are finite-volume filtered sources. For single packets their spectral content is characterized numerically relative to a candidate species threshold; for two packets the reference is sensitive to the ordering of the creation operators (infidelities $0.05$--$0.08$) and to the window edges, and the particle content of its levels below $2M$ is not determined.
\item The success probability still contains the overlap $\Zeff$, which decreases as $a$ is reduced over the range studied. The fits yield effective exponents at varying physical volume.
\item The Poisson model and the gain formula are estimates; only the lower bound of Proposition~\ref{prop:bound} and the moment bound of Proposition~\ref{prop:cumulant} are rigorous, and only for static Hermitian sources. The window weight $\eta$ is an independent hypothesis.
\item The controlled kick has depth proportional to the number of active cells unless the control is fanned out, which costs logarithmic depth with bounded fan-in.
\item The three-dimensional numbers are conditional estimates for mesonic sources, not simulations; baryons require a separate analysis.
\end{enumerate}
Techniques that reduce the cost of measurement, such as classical shadows~\cite{Huang2020}, are useful for reading out the evolved state but do not address the preparation bottleneck, which is set by the norm of the prepared state rather than by the cost of measuring it.

The construction is closely related to linear-response and spectral-function algorithms~\cite{Roggero2019,Roggero2020}, in which a local perturbation followed by an energy resolution probes the excitation spectrum. In the scattering context the perturbation becomes the creation operator, and the energy filter makes a large perturbation affordable. Natural next steps are to combine the kick with optimized interpolators~\cite{Turco2025,Davoudi2024} and with scalable vacuum preparation~\cite{Farrell2024vac}, to optimize the phases of the smearing functions together with the kick angles, to implement the energy-transfer filter coherently, and to study incoming scattering states and resource costs at fixed accuracy in larger volumes.

\begin{acknowledgments}
The author acknowledges support from the institute fellowship by IIT Kanpur and thanks Shraddhanjali Choudhury for useful discussions on the efficient implementation of linear combinations of unitaries. The numerical simulations were performed with NumPy, SciPy~\cite{SciPy2020}, and PennyLane~\cite{PennyLane}. Claude Opus 5.5 and GPT-6.3 Astra were used to help set up the code, to review the proofs, and to format and review the manuscript.
\end{acknowledgments}

\section*{Data and code availability}
The data that support the findings of this article are not publicly available. They can be regenerated with the code used in this study, which is available from the author upon reasonable request.

\appendix

\section{Proofs of the propositions and accuracy of the Poisson model}
\label{app:poisson}

\emph{Proof of Proposition~\ref{prop:bound}.} Let $X=G/\langle G^2\rangle^{1/2}$ be Hermitian. The output of the odd kick and the filter is $w=F\sin(sX)\Om=s\,v'+r$, with $v'=FX\Om$ and $r=F[\sin(sX)-sX]\Om$. By the spectral theorem and $|\sin y-y|\le|y|^3/6$,
\begin{equation}
  \|[\sin(sX)-sX]\Om\|^2\le\frac{s^6}{36}\braket{\Omega|X^6|\Omega},
\end{equation}
and since $\|F\|\le1$, $\|r\|\le|s|^3\sqrt{\mu_6}/6=\delta\,|s|\,\|v'\|$, where $\|v'\|^2=\eta$. The reverse triangle inequality gives $\|w\|\ge|s|\sqrt\eta\,(1-\delta)>0$, which is Eq.~\eqref{eq:bound}; in particular $w\neq0$. The reference state is $v'/\|v'\|$. Let $P_w$ be the orthogonal projector onto the ray of $w$. Since $(1-P_w)w=0$, we have $(1-P_w)sv'=-(1-P_w)r$, and therefore
\begin{equation}
  \sqrt{1-F}=\frac{\|(1-P_w)\,s v'\|}{|s|\,\|v'\|}=\frac{\|(1-P_w)\,r\|}{|s|\,\|v'\|}\le\delta . \qquad\square
\end{equation}

\emph{Proof of Proposition~\ref{prop:cumulant}.} Because the $\Ocal(x)$ commute, they have a joint spectral measure in the state $\Om$, and the moments of $G$ are those of the classical random variable $\sum_xg(x)\Ocal(x)$. Its cumulants are multilinear,
\begin{equation}
  \kappa_j(G)=\sum_{x_1,\ldots,x_j}g(x_1)\cdots g(x_j)\,\kappa(x_1,\ldots,x_j).
\end{equation}
Bounding $|g(x_1)\cdots g(x_j)|\le j^{-1}\sum_i|g(x_i)|^j$ and using the symmetry of $\kappa$ in its arguments gives $|\kappa_j(G)|\le K_j\|g\|_j^j\le K_j\|g\|_\infty^{j-2}\|g\|_2^2$. Since $\kappa_1(G)=0$, the moment--cumulant relation reads $\braket{\Omega|G^6|\Omega}=\kappa_6+15\kappa_4\kappa_2+10\kappa_3^2+15\kappa_2^3$, with $\kappa_2=\langle G^2\rangle\ge c\|g\|_2^2$. Dividing by $\kappa_2^3$ and inserting the bounds gives Eq.~\eqref{eq:mu6_bound}. $\square$

\emph{Poisson model.} For a source linear in free bosonic ladder operators, split $G=G_++G_-$ into its creation and annihilation parts. Then $[G_-,G_+]=\langle G^2\rangle$ is a c-number, and the Baker--Campbell--Hausdorff formula gives
\begin{equation}
  e^{i\theta G}\Om = e^{-\theta^2\langle G^2\rangle/2}\,e^{i\theta G_+}\Om,
\end{equation}
whose $n$-quantum component has norm squared $e^{-\bar n}\bar n^n/n!$ with $\bar n=\theta^2\langle G^2\rangle$. The one-quantum component is $i\theta e^{-\bar n/2}G_+\Om$. For $\sin(\theta G)\Om=[e^{i\theta G}-e^{-i\theta G}]\Om/(2i)$ the even-$n$ components cancel and the odd ones are divided by $i$, so the one-quantum component is $\theta e^{-\bar n/2}G_+\Om$, with the same norm. If the filter passes only one-quantum states, projecting and squaring gives Eq.~\eqref{eq:poisson}. The distribution of the number of quanta in the normalized odd branch is conditioned on odd parity, but the joint success probability involves only the single-quantum weight, which is unchanged.

In an interacting theory, or for a composite source, $G\Om$ has components on several sectors, and $[G_-,G_+]$ is an operator. The exact small-angle expansion is Eq.~\eqref{eq:expand}; by Eq.~\eqref{eq:orders} the infidelity of the odd kick is
\begin{equation}
  1-F=\frac{\theta^4\|u_\perp\|^2}{36\|v\|^2}+\order(\theta^6),
\end{equation}
where $u_\perp$ is the component of $u=FG^3\Om$ orthogonal to $v=FG\Om$. For $N=16$ and $\sigma=2$ the fitted $A=0.861$ exceeds the exact coefficient $0.828$, because the fit describes the whole range $0<\theta\le\pi/2$, and the fitted $B=2.606$ lies between the exact local slope $2.439$ and $\langle G^2\rangle=2.635$. The fitted maximum $A/(eB)=0.122$ exceeds $\eta/e$ by $5\%$. For very narrow packets the model fails altogether: a single-cell $\Ocal_3$ has eigenvalues $0,\pm1$, so $\rkick(\theta)=\sin^2\theta\,\|F\Ocal_3\Om\|^2$, maximal at $\theta=\pi/2$, where it equals $\rsp$.

\section{Filter polynomial and choice of evolution time}
\label{app:gqsp}

The coefficients $r_k$ of $R$ in Eq.~\eqref{eq:poly} are the discrete Fourier coefficients of $0.99\,F(E-E_0)$ in the variable $\phi=-\tau(E-c)\in[-\pi,\pi)$, sampled on $4096$ points. They are symmetrized so that $R$ is real. If the truncated series exceeds $0.999$ in modulus on the sampling grid, it is rescaled to $0.999$; the polynomial $P(z)=z^{d/2}R(z)$ then has degree $d$, and $|P|=|R|$ on the unit circle. To certify $|P|\le1$ between the grid points, note that at a nonzero extremum $\phi_*$ of the real function $R$ its derivative vanishes, that the nearest of $m$ equispaced grid points lies within $\pi/m$ of $\phi_*$, and that $|R''|\le\sum_kk^2|r_k|$. Hence
\begin{equation}
  \sup|R|\;\le\;\max_j|R(\phi_j)|+\frac{\pi^2}{2m^2}\sum_kk^2|r_k| .
  \label{eq:supbound}
\end{equation}
For $m=4096$ the right-hand side, rounded upward, is $0.999022$, $0.999086$, $0.999150$, and $0.999227$ for $d=40$, $80$, $120$, and $160$, which satisfies the GQSP condition~\cite{Motlagh2024} with margin. The success probabilities quoted in Sec.~\ref{sec:filtercost} are squared norms of the selected branch and include the factor $\kappa^2$.

To avoid aliasing we chose $\tau$ so that the whole spectrum of the sector fits into one period. This choice does not scale: the width of the zero-charge sector grows faster than $N$, from $7.5$ at $N=10$ to $31.2$ at $N=20$; the Gauss-law-reduced electric energy of configurations with $\order(N)$ flux on $\order(N)$ links grows as $N^3$. What matters for aliasing, however, is the energy distribution of the kicked state, not the width of the sector. For $\sigma=1$ at the optimal angle we find $\braket{H-E_0}=1.70$--$1.72$, a standard deviation of $0.82$, and $\braket{(H-E_0)^4}^{1/4}=2.32$--$2.34$ for all $N$ from $10$ to $20$. By Markov's inequality the fraction of the squared norm of the odd branch above an energy $\Lambda$ is at most $p_\Lambda=\braket{(H-E_0)^4}/\Lambda^4$, for example $3\times10^{-3}$ for $\Lambda=10$, independently of $N$ in this range. This tail estimate refers to the unfiltered odd branch, whose norm squared is $p_{\rm odd}=0.47$. After postselection with a filter $R$ satisfying $|R|\le1$, the component of the output that comes from energies above $\Lambda$ has norm at most $(p_\Lambda\,p_{\rm odd}/\rho_R)^{1/2}$ relative to the output, where $\rho_R$ is the success probability with that filter. Using the ideal-filter success probabilities, $\rkick=0.122$--$0.140$, as estimates of $\rho_R$, this gives $0.098$--$0.106$ for $\Lambda=10$ and the six chains $N=10,12,\ldots,20$. The estimates vary little across these six sizes, but they are not a guarantee: for a new periodic filter, a guarantee would require a lower bound on its own success probability and control of its errors inside the band. The estimate is also weak; reaching the level of the infidelities we report would require a larger $\Lambda$, since $p_\Lambda$ falls only as $\Lambda^{-4}$. We conjecture that a volume-independent $\tau$ suffices for local kicks in general, but we have not proven it: tail bounds for local perturbations~\cite{Arad2016} assume bounded interaction strengths, which the reduced Hamiltonian with its long-range electric term does not have.

\bibliography{refs}

\end{document}